\documentclass[journal]{IEEEtran}
\usepackage{amsmath,amssymb,amsthm}
\usepackage{booktabs}
\usepackage{cite}
\usepackage{url}
\usepackage{pgfplots}
\pgfplotsset{compat=1.18}

\newtheorem{theorem}{Theorem}
\newtheorem{corollary}{Corollary}
\newtheorem{lemma}{Lemma}
\newtheorem{proposition}{Proposition}
\theoremstyle{definition}
\newtheorem{assumption}{Assumption}
\newtheorem{remark}{Remark}

\newcommand{\ve}{\boldsymbol}

\newcommand{\eg}{\emph{e.g.}}
\newcommand{\ie}{\emph{i.e.}}

\newcommand{\E}{\mathbb{E}}
\newcommand{\dd}{\mathop{}\!\mathrm{d}}

\newcommand{\norm}[1]{\lVert #1\rVert}
\newcommand{\ip}[2]{\langle #1,#2\rangle}
\newcommand{\cint}{\frac{1}{2\pi}\int_{-\pi}^{\pi}}
\DeclareMathOperator{\Span}{Span}
\DeclareMathOperator{\dist}{dist}

\renewcommand{\leq}{\leqslant}
\renewcommand{\geq}{\geqslant}
\renewcommand{\epsilon}{\varepsilon}

\definecolor{sBlue}{HTML}{257DE0}
\definecolor{sOrange}{HTML}{F47230}
\definecolor{sAqua}{HTML}{00A888}
\definecolor{sGray}{HTML}{8C8C8C}
\pgfplotsset{
  paper/.style={
    width=\columnwidth, height=3.9cm,
    axis lines=left, axis line style={black!70}, tick style={black!70},
    tick label style={font=\scriptsize}, label style={font=\footnotesize},
    title style={font=\footnotesize, at={(0,1)}, anchor=south west, yshift=-2pt},
    grid=major, grid style={black!10, line width=0.3pt},
    legend style={font=\scriptsize, draw=none, fill=white, fill opacity=0.9,
      text opacity=1, cells={anchor=west}},
    every axis plot/.append style={line width=0.9pt},
  },
}

\begin{document}

\title{On Dominant Eigenvectors of Toeplitz Covariance Matrices}
\author{Cristian R. Rojas, \IEEEmembership{Senior Member, IEEE}
\thanks{This work was partially supported by the Swedish Research Council under contract number 2023-05170, by the Wallenberg AI, Autonomous Systems and Software Program (WASP), and by the Swedish Civil Defence and Resilience Agency (Project MAD-VAMCHS).}
\thanks{Cristian R. Rojas is with the Department of Decision and Control Systems, KTH Royal Institute of Technology, 100 44 Stockholm, Sweden (e-mail: crro@kth.se).}
\thanks{This work has been submitted to the IEEE for possible publication.
Copyright may be transferred without notice, after which this version may
no longer be accessible.}
}

\maketitle

\begin{abstract}
The dominant eigenvectors of the covariance matrix of $N$ consecutive samples of a stationary process are important in signal processing, as they define its Karhunen--Lo\`eve basis, its maximum-power eigenfilters, and its dominant signal subspace. The usual circulant approximation suggests that they are truncated complex exponentials, but this is not true for the extreme eigenvectors. We consider a continuous spectrum that attains its maximum at finitely many frequencies $\omega_1,\dots,\omega_P$ and decreases quadratically near each of them, with possibly different second derivatives $a_1,\dots,a_P$. We show that the $j$-th largest eigenvalue is below the maximum by $\kappa_j\pi^2/(N+1)^2+o(N^{-2})$, where $\kappa_1\leq\kappa_2\leq\cdots$ are the numbers $a_pm^2$, $m=1,2,\dots$, in increasing order. The eigenvectors approach sinusoids $e^{ik\omega_p}$ with the sine envelopes $\sin(m\pi k/(N+1))$ of the minimum-bias multitapers, and when eigenvalues cluster their eigenspaces converge.
%A rectangular envelope loses power at rate $N^{-1}$ instead of $N^{-2}$.
For a real narrowband process with a peak at $\omega_0\in(0,\pi)$, the two dominant eigenvectors are a cosine and a sine at $\omega_0$ with the same half-sine envelope, and any phase is asymptotically optimal; this gives closed-form, near-optimal eigenfilters and energy-constrained probing and input signals, which are also less sensitive to covariance estimation errors than sample eigenvectors. Unlike gap-based approaches, our proof needs no spectral gap, which fails in this case. It splits the weight vector into one baseband component per peak by a bank of notch filters, and reduces the problem to the vibrating-string equation $-f''=\mu f$ on $[0,1]$, $f(0)=f(1)=0$.
\end{abstract}


%======================================================================
\section{Introduction}
%======================================================================

\IEEEPARstart{T}{oeplitz} matrices arise in the study of stationary processes. If $x(1),\dots,x(N)$ are consecutive samples of a zero-mean, wide-sense stationary process, their covariance matrix $\ve{R}_N$ is Hermitian Toeplitz, and it plays a central role in system identification, linear prediction, and subspace methods for spectral estimation. The eigenvector of $\ve{R}_N$ for the largest eigenvalue has a simple interpretation: Among all weight vectors $\ve{w}$ of unit Euclidean norm, it is the one for which the scalar $y=\ve{w}^{\mathsf H}\ve{x}$ has the largest variance. Equivalently, it is the impulse response of the length-$N$ FIR filter of unit energy that passes the most power from the process. This interpretation corresponds to the eigenfilter of Vaidyanathan and Nguyen~\cite{Vaidyanathan-Nguyen-87}, and also to the first vector of the Karhunen--Lo\`eve basis of the block. The next eigenvectors maximize the same power under orthogonality constraints, and together they span the dominant signal subspaces used in subspace methods such as Pisarenko's method, MUSIC, and ESPRIT~\cite[Ch.~4]{Stoica-Moses-05}. The same matrices arise in array processing, with time replaced by sensor position: for a uniform linear array in a spatially homogeneous field, the spatial covariance matrix is Hermitian Toeplitz, and its dominant eigenvectors are beamformer weights~\cite{Van-Trees-02}.

A common heuristic describes these eigenvectors through the circulant approximation: a large Toeplitz matrix behaves like a circulant matrix, whose eigenvectors are the discrete Fourier transform (DFT) vectors, so the Karhunen--Lo\`eve transform of a long block is approximately the DFT~\cite{Gray-06}. This approximation is accurate in an averaged sense, for the distribution of the eigenvalues, but it does not appropriately describe the extreme eigenvectors. The DFT vector at the peak frequency is a truncated complex exponential, with a rectangular envelope, and the abrupt transitions at the ends of the block cost power at rate $N^{-1}$. As we show, the dominant eigenvectors instead have sine envelopes, which vanish at both ends and lose power only at rate $N^{-2}$.

These sine envelopes are familiar in spectral estimation. Riedel and Sidorenko~\cite{Riedel-Sidorenko-95} introduced the sine tapers $\sin(m\pi k/(N+1))$ as the minimizers of the local bias $\int\nu^2|U(\nu)|^2\dd\nu$ of a taper with DTFT $U$, as an alternative to the discrete prolate spheroidal sequences (DPSS)~\cite{Slepian-78} in the multitaper method~\cite{Thomson-82}. Near a quadratic peak, the power that a unit-norm weight vector fails to capture is, to leading order, the second derivative of the spectrum times this functional (Section~\ref{sec:heuristic}). This heuristic suggests that the sine tapers are, asymptotically, the dominant eigenvectors of every Toeplitz matrix whose symbol has a quadratic maximum; Theorem~\ref{thm:main} makes this precise, even for several maxima. The DPSS, in contrast, maximize the energy concentrated in a fixed band: they are the dominant eigenvectors for a symbol that is flat on a band and discontinuous at its edges, a case not covered by our assumptions.

Toeplitz forms also arise in the design of energy-constrained signals. A probing signal $\ve{u}=[u(1),\dots,u(N)]^{\mathsf T}$ of given energy that maximizes the energy received through a linear time-invariant channel with frequency response $H$ is the top eigenvector of the Toeplitz matrix $\ve{T}_N(|H|^2)$ generated by $|H|^2$, since the received energy is $\cint|H(e^{i\omega})|^2|U(\omega)|^2\dd\omega$. The same problem appears in optimal input design for system identification~\cite{Mehra:74a,Goodwin-Payne-77,Ljung:99}. If a scalar parameter $\theta$ of the model $y(t)=G(z,\theta)u(t)+v(t)$, where $z^{-1}$ is the backward shift and $v$ is white noise of variance $\sigma^2$, is estimated from the full output sequence, the Fisher information is $\sigma^{-2}\ve{u}^{\mathsf T}\ve{T}_N(\Psi)\ve{u}$, where $\Psi(\omega)=|\partial G(e^{i\omega},\theta)/\partial\theta|^2$ is the sensitivity spectrum. Energy-constrained optimal inputs of this eigenvector type go back to Mehra~\cite{Mehra:74b,Mehra:74a}. When the horizon is infinite, the optimal input concentrates its power at the frequency where $\Psi$ is largest~\cite{Goodwin-Payne-77}; our results describe the finite-horizon case.

The eigenvalues of large Toeplitz matrices are well understood. Their distribution is described by Szeg\H{o}'s theorem~\cite{Grenander&Szego:58,Gray-06}. The extreme eigenvalues were studied by Kac, Murdock, and Szeg\H{o}~\cite{Kac-Murdock-Szego-53}, who proved that if the symbol attains its maximum $M$ at a single point and behaves quadratically there, with second derivative $-2a$, then $M-\lambda_j\sim aj^2\pi^2/N^2$ for each fixed $j$. Widom~\cite{Widom-58} obtained the next term of this expansion for even, four times differentiable symbols, and Parter~\cite{Parter-61,Parter-61b} treated maxima of other orders, $M-\Phi(\omega_0+\nu)\sim\beta|\nu|^\alpha$, for which $M-\lambda_j$ is of order $N^{-\alpha}$. Serra~\cite{Serra-96} showed that, when the extremum is attained at several points, the rate of the extreme eigenvalue is determined by the maximal order of the zeros of $M-\Phi$. However, much less is known about the eigenvectors: B\"ottcher, Grudsky, Maksimenko, and Unterberger~\cite{Bottcher-Grudsky-Maksimenko-Unterberger-09} proved that, for each fixed $k$, the $k$-th extreme eigenvector converges to the $k$-th discrete sine vector, with explicit rates, for real integrable (possibly unbounded) symbols $\Phi$ with a unique minimum, at $\omega_0$ say, that satisfy the global condition $\Phi(\omega_0+\nu) \geq \Phi(\omega_0)+a\nu^2$ for all $|\nu|<\pi$, where $a$ is the second derivative at the minimum (a maximum is handled by changing the sign of $\Phi$). Their argument compares the Toeplitz matrix generated by $\Phi$ with the tridiagonal matrix generated by $2-2\cos \nu$, whose eigenvectors are the sine vectors, and uses the gaps between consecutive eigenvalues to pass from eigenvalues to eigenvectors. Earlier, Parter~\cite{Parter-61b} had shown, along subsequences, the convergence of suitably interpolated eigenvectors to the eigenfunctions of a limiting operator, also for a single extremum. A version that requires only a local quadratic behavior at the extremum was announced by Maximenko~\cite{Maximenko-10}, and~\cite{Bottcher-Bogoya-Grudsky-Maximenko-17} surveyed later work on eigenvalue and eigenvector asymptotics.

Existing eigenvector results assume a single extremum. This excludes the most common situation in practice, namely, that of a real narrowband process whose spectrum peaks at a frequency $\omega_0\in(0,\pi)$; since the spectrum is even, the peak also appears at $-\omega_0$. The two largest eigenvalues are then separated by $o(N^{-2})$, and the argument of~\cite{Bottcher-Grudsky-Maksimenko-Unterberger-09} cannot be applied. It is classical that the eigenvectors of a real symmetric Toeplitz matrix can be chosen symmetric or antisymmetric about the midpoint of the block~\cite{Cantoni-Butler-76,Makhoul-81}, but this does not identify their limits. More generally, spectra may have several peaks of equal height with different second derivatives. The eigenvector results we are aware of, including those surveyed in~\cite{Bottcher-Bogoya-Grudsky-Maximenko-17}, concern symbols with a single extremum or the \emph{simple-loop class}, whose symbols have a single maximum and a single minimum. To the best of our knowledge, the limits of the eigenvectors have not been established for symbols with several maxima, nor has the convergence of the dominant eigenspaces when the eigenvalues cluster. For the eigenvalues, Theorem~\ref{thm:main}(a) below refines the rate in~\cite{Serra-96} for quadratic maxima by giving the constant $\kappa_j\pi^2$ for each fixed $j$.

We consider symbols whose maximum is attained at finitely many frequencies $\omega_1,\dots,\omega_P$, with second derivatives $a_1,\dots,a_P$. Theorem~\ref{thm:main} gives the asymptotics of every fixed eigenvalue and the limits of the corresponding eigenvectors, or of the corresponding eigenspaces when eigenvalues cluster. In the limit, the envelopes of the eigenvectors attached to a peak $\omega_p$ behave like the modes of a vibrating string with fixed ends: on the rescaled time axis $x=k/(N+1)\in[0,1]$, each such envelope solves the eigenvalue problem $-a_pf''=\mu f$ with $f(0)=f(1)=0$, whose solutions are $f(x)=\sin(m\pi x)$, $\mu=a_pm^2\pi^2$. After sampling and modulation, these become the sinusoids $e^{ik\omega_p}$ with envelopes $\sin(m\pi k/(N+1))$. In particular, the dominant eigenvectors are related to the flattest peaks. Two cases are presented as corollaries: a single peak (Corollary~\ref{cor:single}), which recovers the results of~\cite{Bottcher-Grudsky-Maksimenko-Unterberger-09,Maximenko-10} with a local instead of a global condition at the maximum, and a real process with an interior peak (Corollary~\ref{cor:real}), where the dominant eigenvectors are a cosine and a sine at $\omega_0$ with the same half-sine envelope, centered on the block. Section~\ref{sec:app} discusses the consequences for eigenfilters, subspace methods, signal design, and array processing; it also quantifies the loss of an arbitrary smooth taper (Proposition~\ref{prop:taper}) and discusses the effect of estimating $\ve{R}_N$ from data.

Our method of proof differs from that of~\cite{Bottcher-Grudsky-Maksimenko-Unterberger-09} in how it passes from eigenvalues to eigenvectors. In~\cite{Bottcher-Grudsky-Maksimenko-Unterberger-09}, a perturbation argument shows that if a test vector, such as the sine vector, has a Rayleigh quotient within $\epsilon$ of $\lambda_j$, and all other eigenvalues are at distance at least $\delta$ from $\lambda_j$ (a spectral gap), then the eigenvector is within $(2\epsilon/\delta)^{1/2}$ of the test vector. This needs $\delta$ to be of order $N^{-2}$, which may fail, \eg, for real-valued processes. Our proof needs no such separation, as it identifies the limits of the eigenvectors directly. The idea of passing to the limit in the eigenvalue equation, through piecewise-linear interpolation and Fourier transforms, goes back to Parter~\cite{Parter-61b}, who used it for a single extremum of arbitrary order; our contribution is a splitting into baseband components that extends it to several peaks and yields the convergence of eigenspaces. The weight vector is passed through a bank of FIR filters, one per peak, each of which removes the other peaks; after demodulation this splits the weight vector exactly into $P$ slowly varying ``baseband'' components. A compactness argument then shows that, after rescaling, the eigenvalue equation of $\ve{R}_N$ converges to that of $P$ uncoupled copies of the aforementioned string problem.
%The envelopes are therefore derived from a limiting variational problem rather than verified a posteriori.

\emph{Notation:} Vectors and matrices appear in bold. $i$ is the imaginary unit, $\bar z$ the complex conjugate of a number $z$, $(\cdot)^{\mathsf H}$ is the conjugate transpose of a matrix, and $\norm\cdot$ the Euclidean norm of a vector or the $L^2(0,1)$ norm of a function. The inner product of vectors $\ve{a}$ and $\ve{b}$ is $\ip{\ve{a}}{\ve{b}}:=\ve{b}^{\mathsf H}\ve{a}$, which is linear in its first argument. For functions $f,\tilde f\in L^2(0,1)$, $\ip{f}{\tilde f}=\int_0^1f\overline{\tilde f}\dd x$, and for elements $\ve{f}=(f^1,\dots,f^P)$ and $\tilde{\ve{f}}=(\tilde f^1,\dots,\tilde f^P)$ of $L^2(0,1)^P$, $\ip{\ve{f}}{\tilde{\ve{f}}}=\sum_q\ip{f^q}{\tilde f^q}$, with norm $\norm{\ve{f}}=\ip{\ve{f}}{\ve{f}}^{1/2}$. For a subspace $\mathcal S$ of $\mathbb C^N$, $\ve{P}_{\mathcal S}$ denotes the orthogonal projection matrix onto $\mathcal S$, and the norm of a matrix is the spectral norm (its largest singular value). Vectors are extended by zero outside their index range, and $\Delta v_k := v_k-v_{k-1}$ denotes the first difference. For a vector $\ve{v}\in\mathbb C^N$, or more generally a finitely supported sequence $(v_k)$, we denote its discrete-time Fourier transform (DTFT) by the corresponding capital letter, $V(\omega)=\sum_k v_ke^{-ik\omega}$. The Fourier transform of $f\in L^2(\mathbb R)$ is denoted $\hat f(\xi)=\int_{\mathbb R}f(x)e^{-ix\xi}\dd x$; a function on $[0,1]$ is extended by zero outside $[0,1]$ before taking its Fourier transform. Frequencies are taken modulo $2\pi$. We identify the unit circle with $\mathbb{T} := \mathbb R/2\pi\mathbb Z$ through $\omega\mapsto e^{i\omega}$, so functions on the unit circle are $2\pi$-periodic functions of $\omega$. Unless stated otherwise, limits and $o(\cdot)$ refer to $N\to\infty$.

%======================================================================
\section{Problem Formulation and Main Results}
%======================================================================

\subsection{Setup}
Let $x(t)$, $t\in\mathbb Z$, be a zero-mean, wide-sense stationary, possibly complex-valued process with autocovariance $r$ and spectral density $\Phi$ related by
\begin{align} \label{eq:acf}
r(\ell)
= \E\{x(t+\ell)\overline{x(t)}\}
= \cint\Phi(\omega)e^{i\ell\omega}\dd\omega .
\end{align}
The covariance matrix of $\ve{x}=[x(1),\dots,x(N)]^{\mathsf T}$ is the Hermitian \emph{Toeplitz matrix} $\ve{R}_N$ with entries $[\ve{R}_N]_{kl}=r(k-l)$ and \emph{symbol} $\Phi$; its eigenvalues are $\lambda_1(\ve{R}_N) \geq \lambda_2(\ve{R}_N) \geq \cdots$. For a weight vector $\ve{w}\in\mathbb C^N$, $W$ is the frequency response of an FIR filter with impulse response $\ve{w}$, hence
\begin{align} \label{eq:power}
\E|\ve{w}^{\mathsf H}\ve{x}|^2
= \ve{w}^{\mathsf H}\ve{R}_N\ve{w}
= \cint\Phi(\omega)|W(\omega)|^2\dd\omega.
\end{align}
The positivity of $\Phi$ is not used in the sequel, so the results hold for any Hermitian Toeplitz matrix whose symbol satisfies the assumptions stated below. Throughout we write
\begin{align*}
h:=\frac{1}{N+1},\qquad s^{(m)}_k:=\sqrt{2h}\,\sin(m\pi kh),\quad k=1,\dots,N.
\end{align*}
For $m=1,\dots,N$ the vectors $\ve{s}^{(m)} = [s^{(m)}_1,\dots,s^{(m)}_N]^{\mathsf T}$ are orthonormal, because in fact they are the eigenvectors of the tridiagonal matrix with $2$ on the diagonal and $-1$ on the off-diagonals~\cite{Grenander&Szego:58}. We call $\ve{s}=\ve{s}^{(1)}$ the \emph{half-sine envelope}.

\subsection{Main Result}

In this subsection we state the main result of our paper. To this end, we introduce our primary assumption:

\begin{assumption}\label{ass:A}
$\Phi$ is real-valued, continuous on $\mathbb{T}$, and attains its maximum $M$ at exactly $P$ distinct frequencies $\omega_1,\dots,\omega_P$. Moreover, for some $a_1,\dots,a_P>0$,
\begin{align} \label{eq:quad}
M-\Phi(\omega_p+\nu)=a_p\nu^2+o_{\nu\to0}(\nu^2),
\quad p=1,\dots,P.
\end{align}
\end{assumption}

Note that the symbol need not be even; even symbols are treated in Section~\ref{sec:real}. Condition \eqref{eq:quad} holds with $a_p=-\Phi''(\omega_p)/2$ whenever $\Phi$ is twice differentiable at $\omega_p$ with $\Phi''(\omega_p)<0$, by Taylor's theorem, but our condition is actually weaker: for example, $M-\Phi(\omega_p+\nu)=a\nu^2+\nu^3\sin(1/\nu)$ satisfies \eqref{eq:quad}, although $\Phi''(\omega_p)$ does not exist.

With each pair $(p,m)$, $p=1,\dots,P$, $m \geq 1$, we associate the number $a_pm^2$ and the vector $\ve{\varphi}^{(p,m)} \in \mathbb{C}^N$ with entries
\begin{align*}
\varphi^{(p,m)}_k := e^{ik\omega_p}s^{(m)}_k,\qquad k=1,\dots,N.
\end{align*}
We sort the numbers $a_pm^2$ in nondecreasing order, with repetitions, as $\kappa_1 \leq \kappa_2 \leq \cdots$, and let $(p_j,m_j)$ be the pair of $\kappa_j$, breaking ties arbitrarily. Set $\kappa_0=-\infty$, $\mathcal Q_{N,0}=\mathcal V_0=\{0\}$. Finally, let $\mathcal V_J := \Span\{\ve{\varphi}^{(p_j,m_j)}\colon j \leq J\}$.

\begin{theorem}\label{thm:main}
Let Assumption~\ref{ass:A} hold. Then:
\begin{enumerate}
\item[(a)] For each fixed $j$,
\begin{align}  \label{eq:eigval}
M - \lambda_j(\ve{R}_N) = \frac{\kappa_j\pi^2}{(N+1)^2}+o(N^{-2}).
\end{align}
\item[(b)] If $\kappa_J<\kappa_{J+1}$ and $\mathcal Q_{N,J}$ is the span of the orthonormal eigenvectors for $\lambda_1(\ve{R}_N),\dots,\lambda_J(\ve{R}_N)$, then the orthogonal projection matrices $\ve{P}_{\mathcal Q_{N,J}}$ and $\ve{P}_{\mathcal V_J}$ onto $\mathcal Q_{N,J}$ and $\mathcal V_J$ satisfy $\norm{\ve{P}_{\mathcal Q_{N,J}}-\ve{P}_{\mathcal V_J}}\to0$.
\item[(c)] If $\kappa_{j-1}<\kappa_j<\kappa_{j+1}$, then $\lambda_j(\ve{R}_N)$ is simple for large $N$, and its unit eigenvectors $\ve{v}^{(N)}$ satisfy
\begin{align} \label{eq:eigvec}
\min_{|\gamma|=1}\bigl\|\ve{v}^{(N)}-\gamma\,\ve{\varphi}^{(p_j,m_j)}\bigr\|\to0.
\end{align}
\end{enumerate}
\end{theorem}

Part~(c) follows from part~(b) with $J=j-1$ and $J=j$, because $\ve{P}_{\mathcal Q_{N,j}}-\ve{P}_{\mathcal Q_{N,j-1}}$ is the projection onto the $j$-th eigenvector and the vectors $\ve{\varphi}^{(p,m)}$ are asymptotically orthonormal (Lemma~\ref{lem:test}(a)).
The proof of Theorem~\ref{thm:main} is given in Section~\ref{sec:proof}.

\begin{remark}\label{rem:unequal}
The ordering of the $\kappa_j$ describes how the dominant eigenvectors are distributed among the peaks. The first eigenvector is defined by the flattest peak, \ie, the one with the smallest $a_p$.
The first eigenvector associated with a sharper peak $\omega_q$ appears only after all vectors $\ve{\varphi}^{(p,m)}$ with $a_pm^2<a_q$, which belong to flatter peaks.
%A sharper peak $\omega_q$ receives only after the flatter peaks have used all envelopes $\ve{s}^{(m)}$ with $a_pm^2<a_q$.
Within each peak the envelopes are the successive sine vectors. When two numbers $a_pm^2$ coincide, the eigenvalues cluster and only the eigenspace is determined, by part~(b).
\end{remark}

%\begin{remark}\label{rem:sign}
%With the opposite convention $[\ve{R}_N]_{kl}=r(l-k)$, the matrix is replaced by its entrywise conjugate, since $\Phi$ is real. The eigenvectors are conjugated as well, so $e^{ik\omega_p}$ becomes $e^{-ik\omega_p}$; the envelopes and \eqref{eq:eigval} are unchanged.
%\end{remark}

\subsection{A Single Peak}
For $P=1$ all $\kappa_j=aj^2$ are distinct, and Theorem~\ref{thm:main} reduces to the following.

\begin{corollary}\label{cor:single}
If Assumption~\ref{ass:A} holds with $P=1$, then, for each $j$, $M-\lambda_j(\ve{R}_N)=aj^2\pi^2/(N+1)^2+o(N^{-2})$, and the unit eigenvectors $\ve{v}_j^{(N)}$ satisfy $\min_{|\gamma|=1}\norm{\ve{v}_j^{(N)}-\gamma\,\ve{\varphi}^{(1,j)}}\to0$, where $\varphi^{(1,j)}_k=e^{ik\omega_1}s^{(j)}_k$.
\end{corollary}

\begin{remark}\label{rem:known}
Corollary~\ref{cor:single} corresponds to~\cite[Th.~1.1]{Bottcher-Grudsky-Maksimenko-Unterberger-09} under the stronger assumptions that $M-\Phi(\omega_1+\nu) \geq a\nu^2$ for all $|\nu|<\pi$ and that the remainder in \eqref{eq:quad} is $O(\nu^4)$; in that case~\cite{Bottcher-Grudsky-Maksimenko-Unterberger-09} also provides the rates $O(N^{-3})$ for the eigenvalues and $O(N^{-1/2})$ for the eigenvectors. The global inequality, however, fails for many spectra of practical interest, for example a sharp peak above a noise floor, since it requires $M-\min\Phi \geq a\pi^2$. The local hypothesis~\eqref{eq:quad} is the one announced in~\cite{Maximenko-10}. On the other hand,~\cite{Bottcher-Grudsky-Maksimenko-Unterberger-09} allows integrable, possibly unbounded symbols, whereas Assumption~\ref{ass:A} requires continuity; the two sets of hypotheses are therefore not nested.
\end{remark}

\subsection{Real-Valued Processes}\label{sec:real}
If $x(t)$ is real, then $r$ is real and even, $\Phi$ is even, and $\ve{R}_N$ is real and symmetric. Suppose that on $[0,\pi]$ the symbol attains its maximum at a single frequency $\omega_0$ and satisfies \eqref{eq:quad} there with second derivative $a$. If $\omega_0=0$ or $\omega_0=\pi$, the maximum is attained at a single point of the unit circle, and Corollary~\ref{cor:single} applies with $P=1$. Since $e^{ik\cdot0}=1$ and $e^{ik\pi}=(-1)^k$, the top eigenvector is then close to $\pm \ve{s}$ (a low-pass filter) or $\pm\bigl((-1)^ks_k\bigr)$ (a high-pass filter), respectively; the phase $\gamma$ can be taken equal to $\pm1$ because $\ve{R}_N$ is real.

If $0<\omega_0<\pi$, Assumption~\ref{ass:A} holds with $P=2$, $\omega_{1,2}=\pm\omega_0$, and $a_1=a_2=a$, so that $\kappa_{2m-1}=\kappa_{2m}=am^2$. Define
\begin{align} \label{eq:CS}
\begin{aligned}
C_k&=\sqrt2\cos\bigl((k-\tfrac{N+1}2)\,\omega_0\bigr)\,s_k,\\
S_k&=\sqrt2\sin\bigl((k-\tfrac{N+1}2)\,\omega_0\bigr)\,s_k, \qquad k=1,\dots,N,
\end{aligned}
\end{align}
a cosine and a sine with the half-sine envelope, both centered on the midpoint $(N+1)/2$ of the block. These vectors span $\mathcal V_2$. $\ve{C}=[C_1,\dots,C_N]^{\mathsf T}$ is symmetric about the midpoint ($C_{N+1-k}=C_k$), $\ve{S}=[S_1,\dots,S_N]^{\mathsf T}$ is antisymmetric, and both have norm $1+O(N^{-1})$.

\begin{corollary}\label{cor:real}
Under the stated assumptions, with $0<\omega_0<\pi$:
\begin{enumerate}
\item[(a)] $M-\lambda_{2m-1}$ and $M-\lambda_{2m}$ equal $am^2\pi^2/(N+1)^2+o(N^{-2})$ for each fixed $m$.
\item[(b)] The span of the two dominant eigenvectors converges to $\Span\{\ve{C},\ve{S}\}$, as in part~(b) of Theorem~\ref{thm:main}.
\item[(c)] $\lambda_1$ and $\lambda_2$ have real orthonormal eigenvectors, one symmetric and one antisymmetric, that converge up to a sign to $\ve{C}$ and $\ve{S}$, respectively.
%The eigenvectors for $\lambda_1$ and $\lambda_2$ can be chosen real and orthonormal, one symmetric and one antisymmetric about the midpoint of the block; up to sign, the symmetric one then converges to $\ve{C}$ and the antisymmetric one to $\ve{S}$.
\end{enumerate}
\end{corollary}

Part~(c) is proved in Section~\ref{sec:proofreal}. The gap $\lambda_1-\lambda_2$ is $o(N^{-2})$, but note that Theorem~\ref{thm:main} does not state whether the cosine-type or the sine-type eigenvector belongs to $\lambda_1$; in the example of Section~\ref{sec:num} the order changes with $N$. When only the dominant two-dimensional subspace is needed, as in subspace methods, part~(b) is the relevant statement.

\subsection{Applications}\label{sec:app}

In this subsection we discuss several applications of our results.

\emph{Closed-form near-optimal weight vectors:} Part~(a) of Corollary~\ref{cor:real} and Lemma~\ref{lem:test}(c) below show that every unit vector $\ve{u}$ in $\Span\{\ve{C},\ve{S}\}$ satisfies $M-\ve{u}^{\mathsf T}\ve{R}_N\ve{u}=a\pi^2/(N+1)^2+o(N^{-2})$, which agrees with $M-\lambda_1$ to this order. Hence, for a real process whose spectrum peaks at $\omega_0\in(0,\pi)$, the vector
\begin{align} \label{eq:closedform}
u_k=\sqrt2\cos\Bigl(\bigl(k-\tfrac{N+1}2\bigr)\omega_0+\alpha\Bigr)s_k, \qquad k=1,\dots,N,
\end{align}
a sinusoid with half-sine envelope, is asymptotically optimal for every phase $\alpha$: both $\ve{u}$ and the top eigenvector fall short of $M$ by approximately $a\pi^2/(N+1)^2$, and they differ by $o(N^{-2})$. It is given in closed form by $\omega_0$ and $N$, so no eigendecomposition is needed, and the phase can be chosen freely. The same holds for complex processes with the half-sine vector $\gamma\ve{\varphi}^{(1,1)}$ of Corollary~\ref{cor:single}.

\emph{Eigenfilters and the circulant approximation:} Interpreted as an FIR filter, \eqref{eq:closedform} is the maximum-output-power eigenfilter~\cite{Vaidyanathan-Nguyen-87} of the process up to $o(N^{-2})$. The DFT vector at $\omega_0$, which the circulant approximation of $\ve{R}_N$ would suggest, is the truncated sinusoid $u_k\propto\cos(k\omega_0)$. Its rectangular envelope loses power at rate $N^{-1}$ (Section~\ref{sec:heuristic}), so its relative excess loss grows without bound as $N$ increases. Tapers that vanish at both ends lose power at rate $N^{-2}$, with a constant given by the following result, proved in Section~\ref{sec:proofprop}.

\begin{proposition}\label{prop:taper}
Let Assumption~\ref{ass:A} hold, and let $f\neq0$ be a continuous complex-valued function on $[0,1]$, with $f(0)=f(1)=0$ and a square-integrable weak derivative. For a bounded sequence $(\ve{\beta}^{(N)})_N$ in $\mathbb C^P$, let $\ve{u}^{(N)}\in\mathbb{C}^N$ have entries $u_k^{(N)}:=\sqrt h\,f(kh)\sum_p\beta^{(N)}_pe^{ik\omega_p}$, $k=1,\dots,N$. Then
\begin{align*}
\norm{\ve{u}^{(N)}}^2-\norm{f}^2\norm{\ve{\beta}^{(N)}}^2&\to0,\\
\frac{E_N(\ve{u}^{(N)})}{h^2}-\norm{f'}^2\sum_pa_p|\beta^{(N)}_p|^2&\to0.
\end{align*}
\end{proposition}

For a single peak, or for equal second derivatives $a_p=a$, the normalized loss $E_N(\ve{u}^{(N)})/\norm{\ve{u}^{(N)}}^2$ of the taper is therefore $a\pi^2h^2\rho(f)+o(h^2)$, with $\rho(f):=\norm{f'}^2/(\pi^2\norm{f}^2)$. Writing $f=\sum_mc_m\psi_m$ with $\psi_m(x)=\sqrt2\sin(m\pi x)$, integration by parts gives $\norm{f'}^2=\sum_mm^2\pi^2|c_m|^2\geq\pi^2\norm f^2$, so $\rho(f)\geq1$, with equality only for the half-sine envelope. For the Hann envelope $f(x)=\sin^2(\pi x)$, $\rho(f)=4/3$. For the real vector~\eqref{eq:closedform}, Proposition~\ref{prop:taper} applies with $f=\psi_1$ and $|\beta_1^{(N)}|=|\beta_2^{(N)}|=1/\sqrt2$, and gives again the loss $a\pi^2h^2+o(h^2)$.

\emph{Narrowband processes and subspace methods:} Assumption~\ref{ass:A} requires a continuous spectrum, so it covers narrowband processes, such as autoregressive processes with poles close to the unit circle or sinusoids with random phase or frequency drift, but not the line spectra of the model of sinusoids in white noise used by MUSIC and ESPRIT. The two cases differ: for a line spectrum, the signal subspace is spanned exactly by truncated exponentials, whereas for a narrowband continuous spectrum the dominant eigenvectors have sine envelopes, and their eigenvalues cluster, by Theorem~\ref{thm:main}(a), within $O(N^{-2})$ of each other.

\emph{Estimated covariance matrices:} In practice $\ve{R}_N$ is estimated, \eg, by the sample covariance $\hat{\ve{R}}_N$ of $K$ snapshots. By the Davis--Kahan theorem~\cite{Davis-Kahan-70}, in the form of~\cite[Th.~2]{Yu-Wang-Samworth-15}, which is stated for real symmetric matrices and thus covers real processes, the sine of the largest principal angle between the dominant $J$-dimensional eigenspaces of $\hat{\ve{R}}_N$ and $\ve{R}_N$ is at most $2\sqrt J\,\norm{\hat{\ve{R}}_N-\ve{R}_N}/\delta_J$, where $\delta_J:=\lambda_J-\lambda_{J+1}$ (Fact~A8 in the Appendix). By Theorem~\ref{thm:main}(a), $\delta_J=(\kappa_{J+1}-\kappa_J)\pi^2h^2+o(h^2)$, so this guarantee deteriorates as $N^2$ for a fixed estimation error. Since the bulk of the spectrum of $\ve{R}_N$ lies far below $M$, even a small component of the estimated eigenvector outside the dominant eigenspace is costly. The vector~\eqref{eq:closedform}, in contrast, requires only an estimate of $\omega_0$, and its loss increases smoothly with the frequency error: by~\eqref{eq:quad}, and since the DTFT of the half-sine envelope has even magnitude, a small error $\delta$ adds approximately $a\delta^2$ to $E_N$, independently of $N$. A natural estimate of $\omega_0$ is the maximizer of $\ve{u}(\omega)^{\mathsf T}\hat{\ve{R}}_N\ve{u}(\omega)$, where $\ve{u}(\omega)$ is~\eqref{eq:closedform} with $\omega_0$ replaced by $\omega$, \ie, the peak of the averaged periodogram with the half-sine taper. Section~\ref{sec:num} shows that this simple procedure is substantially better than the top eigenvector of the sample covariance, and better than the top eigenvector of a Toeplitz-structured estimate when data are scarce or the peak is broad, although not when data are abundant and the peak is sharp.

\emph{Array processing:} For a uniform linear array, the index $k$ is the sensor position and $\omega$ the spatial frequency, related to the direction of arrival. A spatially spread source, with a continuous angular power density, produces a spatial spectrum with a peak at the spatial frequency of its mean direction. Several spread sources whose spatial spectra have the same peak value produce several peaks of equal height; note that, for equal total powers, a source with a larger angular spread has a lower peak. The results then state that the dominant eigenbeamformers steer to the peaks with a half-sine aperture taper, and that, if the peaks have different curvatures, for example because the angular spreads differ, the order in which the eigenbeamformers are attached to the sources is given by the numbers $a_pm^2$. Since exactly equal peak heights are not generic, the case of nearly equal heights, discussed in Section~\ref{sec:concl2}, is relevant in practice for several sources.

\emph{Energy-constrained probing and input design:} For the problems described in the Introduction, with a real channel or system whose gain $|H|^2$ or sensitivity spectrum $\Psi$ peaks at $\omega_0\in(0,\pi)$, \eqref{eq:closedform} is an asymptotically optimal probing signal or input for every phase $\alpha$. Both it and the optimal signal fall short of the infinite-horizon value $M$ (per unit energy, and per unit noise variance for input design) by approximately $a\pi^2/(N+1)^2$.

\subsection{Heuristic Explanation}\label{sec:heuristic}
For $\ve{w}\in\mathbb C^N$, we can define, via \eqref{eq:power} and Parseval's identity, the Toeplitz form (or \emph{loss})
\begin{align} \label{eq:loss}
E_N(\ve{w}):=M\norm{\ve{w}}^2 - \ve{w}^{\mathsf H}\ve{R}_N\ve{w} = \cint g(\omega)|W(\omega)|^2\dd\omega,
\end{align}
with symbol $g=M-\Phi \geq 0$. For a unit vector $\ve{w}$, $E_N(\ve{w})$ is the power that $\ve{w}$ fails to capture from $\ve{R}_N$.
%: it is the squared magnitude $|W|^2$ of the frequency response of the filter, weighted by the drop $g$ of $\Phi$ below its maximum.
By the Courant--Fischer theorem~\cite{Horn-Johnson-12}, we can characterize the eigenvalues and eigenvectors of $\ve{R}_N$ by analyzing $E_N$; for our asymptotic analysis, however, we replace $g$ by a simpler symbol. 
Consider first a single peak and write $w_k=e^{ik\omega_1}u_k$. Then the loss becomes $\cint g(\omega_1+\nu)|U(\nu)|^2\dd\nu$, where $U$ is the DTFT of $\ve{u}$.
If $g(\omega_1+\nu)$ were exactly $a\nu^2$, this would be $a$ times the local bias of~\cite{Riedel-Sidorenko-95}.
From~\eqref{eq:quad}, $g(\omega_1+\nu) \approx a\nu^2$ for small $\nu$; however, since $U$ is $2\pi$-periodic, we instead replace $g(\omega_1+\nu)$ by $b(\nu):=|1-e^{-i\nu}|^2=2-2\cos\nu$, the squared gain of the first-difference filter $1-z^{-1}$, which behaves like $\nu^2$ near $0$. Parseval's identity gives
\begin{align} \label{eq:diff}
\cint b(\nu)|U(\nu)|^2\dd\nu=\sum_{k=1}^{N+1}|\Delta u_k|^2 ,
\end{align}
where $u_0=u_{N+1}=0$. This is the quadratic form of the tridiagonal matrix mentioned above, whose eigenvectors are the $\ve{s}^{(m)}$ with eigenvalues $b(m\pi h)\approx m^2\pi^2h^2$. The sum in \eqref{eq:diff} includes the steps from $0$ to $u_1$ and from $u_N$ back to $0$; for the constant envelope $u_k=N^{-1/2}$ it equals $2/N$, so a truncated sinusoid, such as the DFT vector closest to the peak, loses power at rate $N^{-1}$ instead of $N^{-2}$.

With several peaks, a weight vector can place energy near each of them. The first difference is then replaced by an FIR filter with a zero at every peak, and the weight vector is split into one baseband component per peak. Each component pays the single-peak price $a_p\sum|\Delta u_k|^2$ at its own peak, and the components do not interact because their carriers are separated by a fixed distance, much larger than the resolution $1/N$. Our proof also shows that $g$, which agrees with $a_pb$ only near each peak, cannot be exploited elsewhere; this is done by passing to a continuous-time limit in which only frequencies within $O(h)$ of the peaks matter.

%======================================================================
\section{Proof of Theorem~\ref{thm:main}} \label{sec:proof}
%======================================================================

The proof passes to the limit in the eigenvalue equation $\ve{R}_N\ve{v}=\lambda\ve{v}$. Sections~\ref{sec:cmp} and~\ref{sec:base} develop preliminaries, namely, a notch filter that replaces the symbol $g$, and the splitting of a weight vector into one baseband component per peak. In Section~\ref{sec:limit} we show that the baseband components of weight vectors with loss $O(h^2)$ converge to functions on $[0,1]$. In Section~\ref{sec:test} we show that, tested against the vectors $\ve{\varphi}^{(q,m)}$, the eigenvalue equation divided by $h^2$ converges to the eigenvalue problem $-a_q(f^q)''=\mu f^q$, $f^q(0)=f^q(1)=0$. Section~\ref{sec:concl} combines these results with the Courant--Fischer theorem, which gives the a priori bound $M-\lambda_j=O(h^2)$ and ensures that no eigenvalue of the limit problem is skipped. Section~\ref{sec:proofprop} proves Proposition~\ref{prop:taper}, and the facts from analysis used in this section are collected in the Appendix.

\subsection{Comparison with a Notch Filter}\label{sec:cmp}
We first show that the loss $E_N$ is equivalent to the energy at the output of an FIR filter with a zero at each peak.

Let $z_q:=e^{i\omega_q}$ for $q = 1, \dots, P$, and let
\begin{align*}
D(z):=\prod_{q=1}^P(1-z_qz^{-1}),
\end{align*}
an FIR filter whose frequency response vanishes at the peaks, with $|D(e^{i\omega})|^2=\prod_{q}b(\omega-\omega_q)$. For a weight vector $\ve{w}$, let $\ve{e} := D(z)\ve{w}$ denote the output of this filter for the zero-extended input. By Parseval's identity, $\norm{\ve{e}}^2=\cint|D(e^{i\omega})|^2|W(\omega)|^2 \dd\omega$. For $\nu\in\mathbb R$, let $|\nu|_{\mathbb T}:=\min_{k\in\mathbb Z}|\nu-2\pi k|$ be the distance from $\nu$ to the nearest multiple of $2\pi$, and let $d(\omega):=\min_p|\omega-\omega_p|_{\mathbb T}$ be the distance from $\omega$ to the nearest peak.

\begin{lemma}\label{lem:cmp}
\leavevmode
\begin{enumerate}
\item[(a)] There are constants $0<c_1 \leq c_2$ such that $c_1|D(e^{i\omega})|^2 \leq g(\omega) \leq c_2|D(e^{i\omega})|^2$ for all $\omega$.
\item[(b)] There are constants $c_3,c_4>0$ such that $g(\omega)\geq c_3\,d(\omega)^2$ and $g(\omega_q+\nu)\leq c_4\,b(\nu)$ for all $\omega$, $\nu$, and $q$.
\end{enumerate}
\end{lemma}

\begin{proof}
(a) Away from the peaks, $g/|D|^2$ is continuous and positive, and at $\omega_p$ it tends to $a_p/\prod_{q\ne p}b(\omega_p-\omega_q)>0$ by \eqref{eq:quad}. It thus extends to a continuous positive function on $\mathbb T$, which has a positive minimum and a finite maximum. (b) The upper bound follows from part~(a) and $|D(e^{i(\omega_q+\nu)})|^2\leq 4^{P-1}b(\nu)$. For the lower bound, near each $\omega_p$ the nearest peak is $\omega_p$ itself, so $g/d^2\to a_p$ by \eqref{eq:quad}. Hence $g/d^2$ also extends to a continuous positive function on $\mathbb T$, and its minimum gives $c_3$.
\end{proof}

By Lemma~\ref{lem:cmp}(a), for every $\ve{w}$,
\begin{align} \label{eq:sand}
c_1\norm{\ve{e}}^2 \leq E_N(\ve{w}) \leq c_2 \norm{\ve{e}}^2 .
\end{align}

\subsection{Baseband Components}\label{sec:base}
We now use the filter $D(z)$ to split a weight vector into one slowly varying component per peak.

Let $D_q(z):=D(z)/(1-z_qz^{-1})=\prod_{p\ne q}(1-z_pz^{-1})=\sum_{l=0}^{P-1}d_{q,l}z^{-l}$. This FIR filter of order $P-1$ removes all peaks except $\omega_q$, and its gain $D_q(z_q)$ at $\omega_q$ is nonzero because the peaks are distinct. For a weight vector $\ve{w}$ we define its baseband components
\begin{align*}
A^{q}_k := \frac{z_q^{-k}\,(D_q(z)\ve{w})_k}{D_q(z_q)},\qquad q=1,\dots,P;
\end{align*}
\ie, $\ve{A}^q$ is obtained by removing the other peaks and shifting $\omega_q$ to $0$. For $P=1$, we simply have $A^1_k=e^{-ik\omega_1}w_k$. Throughout the rest of the proof, $n:=N+P$; note that $nh\to1$.

The next lemma shows that, near $\nu=0$, the DTFT of $\ve{A}^q$ is essentially the DTFT of $\ve{w}$ near $\omega_q$, and that the first differences of $\ve{A}^q$ are given by the output $\ve{e}$ of the notch filter.

\begin{lemma}\label{lem:env}
For every $\ve{w}\in\mathbb C^N$:
\begin{enumerate}
\item[(a)] $A^q_k=0$ for $k \leq 0$ and $k \geq n$, and the DTFT $\hat A^q(\nu)=\sum_kA^q_ke^{-ik\nu}$ of $\ve{A}^q$ satisfies
\begin{align*}
\hat A^q(\nu)=\frac{D_q(e^{i(\omega_q+\nu)})}{D_q(z_q)}\,W(\omega_q+\nu).
\end{align*}
\item[(b)] $\Delta A^q_k=z_q^{-k}e_k/D_q(z_q)$, so $\norm{\Delta \ve{A}^q}=\norm{\ve{e}}/|D_q(z_q)|$.
\end{enumerate}
\end{lemma}

\begin{proof}
(a) Since $w_k\ne0$ only for $1 \leq k \leq N$, $(D_q(z)\ve{w})_k=\sum_ld_{q,l}w_{k-l}$ can be nonzero only for $1 \leq k \leq N+P-1 = n-1$. The DTFT of $D_q(z)\ve{w}$ is $D_q(e^{i\omega})W(\omega)$, and multiplication by $z_q^{-k}=e^{-ik\omega_q}$ shifts it by $\omega_q$. (b) $(D_q(z)\ve{w})_k-z_q(D_q(z)\ve{w})_{k-1}=((1-z_qz^{-1})D_q(z)\ve{w})_k =(D(z)\ve{w})_k=e_k$.
\end{proof}

By Lemma~\ref{lem:env}(b) and \eqref{eq:sand}, $\norm{\Delta \ve{A}^q}^2 \leq E_N(\ve{w})/(c_1|D_q(z_q)|^2)$, so the components of a weight vector with small loss are slowly varying.

\subsection{Continuous-Time Limit}\label{sec:limit}
We now map the baseband components to functions on $[0,1]$ and show that, for weight vectors with loss $O(h^2)$, these functions converge along subsequences.

We use Plancherel's identity and the Fourier characterization of square-integrable weak derivatives, $\widehat{f'}(\xi)=i\xi\hat f(\xi)$ (Fact~A1 in the Appendix). For $\ve{v}=[v_0,\dots,v_n]^{\mathsf T}$ with $v_0=v_n=0$, let $I_n\ve{v}$ be the continuous, piecewise-linear function on $[0,1]$ with $(I_n\ve{v})(k/n):=\sqrt n\,v_k$ for $k = 0, \dots, n$. The next lemma shows that $I_n$ turns first differences into derivatives, and maps vectors with first differences of order $1/n$ to a precompact set of continuous functions.

\begin{lemma}\label{lem:interp}
\leavevmode
\begin{enumerate}
\item[(a)] $\norm{(I_n\ve{v})'}^2=n^2\norm{\Delta \ve{v}}^2$.
\item[(b)] If $(n\norm{\Delta \ve{v}^{(n)}})_n$ is bounded, then $(I_n\ve{v}^{(n)})_n$ has a subsequence that converges uniformly on $[0,1]$. Each such limit $f$ vanishes at $0$ and $1$ and has a square-integrable weak derivative.
\end{enumerate}
\end{lemma}

\begin{proof}
(a) On the cell $[(k-1)/n,k/n]$, $I_n\ve{v}$ is linear with slope $n^{3/2}\Delta v_k$, so the cell contributes $n^3|\Delta v_k|^2/n=n^2|\Delta v_k|^2$ to $\norm{(I_n\ve{v})'}^2$; summing over $k=1,\dots,n$ gives the claim, since $\Delta v_k=0$ for $k\leq 0$ and $k\geq n+1$.
(b) Write $f_n=I_n\ve{v}^{(n)}$. By Cauchy--Schwarz and part~(a), $|f_n(x)-f_n(y)| \leq \norm{f_n'}|x-y|^{1/2}$, and $f_n(0)=0$. The functions are therefore uniformly bounded and equicontinuous, and the Arzel\`a--Ascoli theorem~\cite[Th.~7.25]{Rudin-76} gives the subsequence. Its limit $f$ vanishes at $0$ and $1$, as each $f_n$ does. Extended by zero, $f_n$ is continuous and piecewise linear, so $\xi\hat f_n(\xi)$ is the Fourier transform of $f_n'$, and $\hat f_n\to\hat f$ pointwise along the subsequence, since $|\hat f_n-\hat f|\leq\int_0^1|f_n-f|$. By Fatou's lemma and Plancherel's identity, $\int\xi^2|\hat f|^2\dd\xi\leq2\pi\liminf\norm{f_n'}^2<\infty$, so $f$ has a square-integrable derivative.
\end{proof}

For a weight vector $\ve{w}$ let $\ve{f}_N:=(I_n\ve{A}^1,\dots,I_n\ve{A}^P) \in L^2(0,1)^P$. The next lemma shows that the baseband components of a sequence of weight vectors with loss $O(h^2)$ converge, along subsequences, to functions that vanish at $0$ and $1$ and have square-integrable derivatives, that the DTFT of the weight vectors, zoomed around each peak, converges to the Fourier transform of the corresponding limit, and that inner products converge as well.

\begin{lemma}\label{lem:limit}
Let $(\ve{w}^{(N)})_N$ be a sequence of vectors with $E_N(\ve{w}^{(N)})=O(h^2)$, and let $W^{(N)}$ be their DTFTs. Then $(\ve{f}_N)_N$ has a subsequence that converges uniformly to some $\ve{f}$, and each $f^q$ vanishes at $0$ and $1$ and has a square-integrable weak derivative. Along any such subsequence:
\begin{enumerate}
\item[(a)] for each $q$ and $L>0$, $n^{-1/2}W^{(N)}(\omega_q+\xi/n)\to\hat f^q(\xi)$ uniformly for $|\xi|\leq L$;
\item[(b)] if $\tilde{\ve{w}}^{(N)}$ is a second such sequence with $\tilde{\ve{f}}_N\to\tilde{\ve{f}}$ along the same subsequence, then $\ip{\ve{w}^{(N)}}{\tilde{\ve{w}}^{(N)}}\to \ip{\ve{f}}{\tilde{\ve{f}}}$.
\end{enumerate}
\end{lemma}

\begin{proof}
By \eqref{eq:sand} and Lemma~\ref{lem:env}(b), $n\norm{\Delta \ve{A}^q}=O(1)$, so Lemma~\ref{lem:interp}(b), applied to each $q$ in turn, gives the subsequence and the properties of $f^q$.
(a) Write $f^q_N=I_n\ve{A}^q$. By Lemma~\ref{lem:env}(a), $A^q_k=0$ unless $1\leq k\leq n-1$, and by definition of $I_n$, $A^q_k=n^{-1/2}f^q_N(k/n)$. Hence $n^{-1/2}\hat A^q(\xi/n)=n^{-1}\sum_{k=1}^{n}f^q_N(k/n)e^{-i\xi k/n}$. Replacing $f^q_N$ by $f^q$ changes this sum by at most $\sup_x|f^q_N(x)-f^q(x)|$, and the resulting Riemann sum converges to $\hat f^q(\xi)$ uniformly for $|\xi|\leq L$, since $f^q(x)e^{-i\xi x}$ is uniformly continuous on $[0,1]\times[-L,L]$. Finally, by Lemma~\ref{lem:env}(a), $n^{-1/2}W^{(N)}(\omega_q+\xi/n)$ equals $n^{-1/2}\hat A^q(\xi/n)$ times $D_q(z_q)/D_q(e^{i(\omega_q+\xi/n)})$, and the latter factor tends to $1$ uniformly for $|\xi|\leq L$.

(b) Fix $L>0$, and let $N$ be large enough that the intervals $|\omega-\omega_q|\leq L/n$ are disjoint. Outside these intervals, $d(\omega)>L/n$, so $g(\omega)\geq c_3L^2/n^2$ by Lemma~\ref{lem:cmp}(b). Hence the part of $\cint|W^{(N)}|^2\dd\omega$ outside the intervals is at most $n^2E_N(\ve{w}^{(N)})/(c_3L^2)=O(L^{-2})$, uniformly in $N$, and similarly for $\tilde W^{(N)}$. Now write $\ip{\ve{w}^{(N)}}{\tilde{\ve{w}}^{(N)}}=\cint W^{(N)}\overline{\tilde W^{(N)}}\dd\omega$. By Cauchy--Schwarz, the part of this integral outside the intervals is $O(L^{-2})$, while, with $\omega=\omega_q+\xi/n$ and by part~(a), the part over the $q$-th interval tends to $\frac1{2\pi}\int_{-L}^{L}\hat f^q\,\overline{\hat{\tilde f}^q}\dd\xi$. Letting $L\to\infty$ and using Plancherel's identity gives the claim.
\end{proof}

\subsection{Test Vectors and the Limit Equation}\label{sec:test}
Let $\psi_m(x):=\sqrt2\sin(m\pi x)$, and let $\ve{e}^{(q,m)}\in L^2(0,1)^P$ be the element whose $q$-th component is $\psi_m$ and other components are zero. The functions $\psi_m$, $m\geq1$, form an orthonormal basis of $L^2(0,1)$~\cite[Ch.~4]{Rudin87}, so the elements $\ve{e}^{(q,m)}$ form an orthonormal basis of $L^2(0,1)^P$. Let also
\begin{align*}
B_N(\ve{w},\tilde{\ve{w}})&:=M\ip{\ve{w}}{\tilde{\ve{w}}}-\tilde{\ve{w}}^{\mathsf H}\ve{R}_N\ve{w}\\
&\phantom{:}=\cint g(\omega)W(\omega)\overline{\tilde W(\omega)}\dd\omega
\end{align*}
be the sesquilinear form of the loss, so that $E_N(\ve{w})=B_N(\ve{w},\ve{w})$.
%The next lemma shows that the vectors $\ve{\varphi}^{(q,m)}$ are discrete counterparts of the elements $\ve{e}^{(q,m)}$, and that $B_N/h^2$, applied to them, converges to the sesquilinear form of the string problem.
The next lemma shows that the vectors $\ve{\varphi}^{(q,m)}$ are the discrete counterparts of the modes $\ve{e}^{(q,m)}$ of the limit problem, in the sense that their functions $\ve f_N$ converge to $\ve e^{(q,m)}$, so that inner products with them, and $B_N/h^2$ evaluated at them, converge to the corresponding quantities for $\ve e^{(q,m)}$ in the string problem.

\begin{lemma}\label{lem:test}
\leavevmode
\begin{enumerate}
\item[(a)] $E_N(\ve{\varphi}^{(q,m)})=O(h^2)$, and the functions $\ve{f}_N$ of $\ve{\varphi}^{(q,m)}$ converge uniformly to $\ve{e}^{(q,m)}$. In particular, $\ip{\ve{\varphi}^{(p,m)}}{\ve{\varphi}^{(q,\tilde m)}}$ tends to $1$ if $(p,m)=(q,\tilde m)$ and to $0$ otherwise.
\item[(b)] If $\ve{w}^{(N)}$ and $\ve{f}$ are as in Lemma~\ref{lem:limit}, then, along the corresponding subsequence, $\ip{\ve{w}^{(N)}}{\ve{\varphi}^{(q,m)}}\to\ip{f^q}{\psi_m}$ and
\begin{align} \label{eq:weak}
\frac{B_N(\ve{w}^{(N)},\ve{\varphi}^{(q,m)})}{h^2}\to a_qm^2\pi^2\ip{f^q}{\psi_m}.
\end{align}
\item[(c)] For a fixed $J$, if $\ve{u}^{(N)}=\sum_{j\leq J}\beta^{(N)}_j\ve{\varphi}^{(p_j,m_j)}$ with $\ve{\beta}^{(N)}\to\ve{\beta}$, then $E_N(\ve{u}^{(N)})/h^2\to\sum_{j\leq J}\kappa_j\pi^2|\beta_j|^2$.
\end{enumerate}
\end{lemma}

\begin{proof}
(a) Write $\ve{s}=\ve{s}^{(m)}$, extended by zero, and let $S$ be its DTFT, so that the DTFT of $\ve{\varphi}=\ve{\varphi}^{(q,m)}$ at $\omega_q+\nu$ is $S(\nu)$. Since $\ve{s}$ is a unit eigenvector of the tridiagonal matrix with $2$ on the diagonal and $-1$ on the off-diagonals, with eigenvalue $b(m\pi h)$, \eqref{eq:diff} gives
\begin{align} \label{eq:sineloss}
\cint b(\nu)|S(\nu)|^2\dd\nu=b(m\pi h)\leq m^2\pi^2h^2.
\end{align}
By Lemma~\ref{lem:cmp}(b), $E_N(\ve{\varphi})=\cint g(\omega_q+\nu)|S(\nu)|^2\dd\nu\leq c_4m^2\pi^2h^2$. To identify the baseband components of $\ve{\varphi}$, extend $\psi_m$ by zero outside $[0,1]$. Since $\psi_m(0)=\psi_m(1)=0$, $s_k=\sqrt h\,\psi_m(kh)$ for all $k\in\mathbb Z$. For each fixed $l$ and $0\leq k\leq n$, $|(k-l)h-k/n|\leq|nh-1|+lh=O(h)$, so, as $\psi_m$ is Lipschitz and $\sqrt{nh}=1+O(h)$, $\sqrt n\,s_{k-l}=\psi_m(k/n)+O(h)$ uniformly in $k$. Hence the $p$-th baseband component of $\ve{\varphi}$ satisfies
\begin{align*}
\sqrt n\,A^p_k&=\Bigl(\frac{z_q}{z_p}\Bigr)^k\sum_l\frac{d_{p,l}z_q^{-l}}{D_p(z_p)}\sqrt n\,s_{k-l}\\
&=\Bigl(\frac{z_q}{z_p}\Bigr)^k\frac{D_p(z_q)}{D_p(z_p)}\psi_m\Bigl(\frac kn\Bigr)+O(h)
\end{align*}
uniformly in $k$. Since $D_p(z_q)=0$ for $p\neq q$, the interpolants $I_n\ve{A}^p$ converge uniformly to $0$ for $p\neq q$, and to $\psi_m$ for $p=q$. The last claim follows from Lemma~\ref{lem:limit}(b).

(b) The first claim follows from part~(a) and Lemma~\ref{lem:limit}(b). For~\eqref{eq:weak}, write $\ve{w}=\ve{w}^{(N)}$ and $\ve{\varphi}=\ve{\varphi}^{(q,m)}$, and define, for $|\xi|\leq\pi n$,
\begin{align*}
X_N(\xi)&:=\frac{g(\omega_q+\xi/n)}{h\sqrt{b(\xi/n)}}\,\frac{W(\omega_q+\xi/n)}{\sqrt n},\\
Y_N(\xi)&:=\frac{\sqrt{b(\xi/n)}}{h}\,\frac{S(\xi/n)}{\sqrt n},
\end{align*}
with $X_N(0):=0$, and $X_N(\xi)=Y_N(\xi):=0$ for $|\xi|>\pi n$. The change of variables $\omega=\omega_q+\xi/n$ gives
\begin{align} \label{eq:pairing}
\frac{B_N(\ve{w},\ve{\varphi})}{h^2}=\frac1{2\pi}\int_{\mathbb R}X_N(\xi)\overline{Y_N(\xi)}\dd\xi.
\end{align}
We show below that $X_N\to X:=a_q|\xi|\hat f^q$ weakly and $Y_N\to Y:=|\xi|\hat\psi_m$ strongly in $L^2(\mathbb R)$. Then the right side of \eqref{eq:pairing} tends to $(a_q/2\pi)\int\xi^2\hat f^q\,\overline{\hat\psi_m}\dd\xi=a_q\ip{(f^q)'}{\psi_m'}$ by Plancherel's identity, and integration by parts, with $f^q(0)=f^q(1)=0$ and $\psi_m''=-m^2\pi^2\psi_m$, gives $\ip{(f^q)'}{\psi_m'}=m^2\pi^2\ip{f^q}{\psi_m}$.

By Lemma~\ref{lem:cmp}(b), $g(\omega_q+\nu)^2\leq c_4b(\nu)g(\omega_q+\nu)$, so $\frac1{2\pi}\int|X_N|^2\dd\xi\leq c_4E_N(\ve{w})/h^2=O(1)$. Moreover, $\sqrt{b(\xi/n)}/h\to|\xi|$ uniformly on bounded intervals, since $b(\nu)=\nu^2+O(\nu^4)$ and $nh\to1$. Also, by \eqref{eq:quad}, $g(\omega_q+\nu)/b(\nu)\to a_q$ as $\nu\to0$, and since $|\xi/n|\leq L/n$ for $|\xi|\leq L$, $g(\omega_q+\xi/n)/b(\xi/n)\to a_q$ uniformly for $0<|\xi|\leq L$. Hence $X_N\to X$ uniformly on bounded intervals by Lemma~\ref{lem:limit}(a), and, since $(X_N)$ is bounded in $L^2(\mathbb R)$ and $X\in L^2(\mathbb R)$ by Lemma~\ref{lem:limit}, $X_N\to X$ weakly by Fact~A4(a) in the Appendix. Similarly, $Y_N\to Y$ uniformly on bounded intervals, by part~(a) and Lemma~\ref{lem:limit}(a) applied to $\ve{\varphi}$. By \eqref{eq:sineloss} and Plancherel's identity, $\frac1{2\pi}\int|Y_N|^2\dd\xi=b(m\pi h)/h^2\to m^2\pi^2=\norm{\psi_m'}^2=\frac1{2\pi}\int|Y|^2\dd\xi$, so $(Y_N)$ is bounded, $Y_N\to Y$ weakly, and hence strongly, by Fact~A4(a) and~(b). Fact~A4(c) then gives the convergence of the right side of~\eqref{eq:pairing}.

(c) Write $\ve{\varphi}_j=\ve{\varphi}^{(p_j,m_j)}$. By parts~(a) and~(b), the latter applied with $\ve{w}^{(N)}=\ve{\varphi}_j$,
\begin{align} \label{eq:trial}
\begin{aligned}
(\ve{G}_N)_{ij}&:=\ip{\ve{\varphi}_j}{\ve{\varphi}_i}\to\delta_{ij},\\
(\ve{K}_N)_{ij}&:=h^{-2}B_N(\ve{\varphi}_j,\ve{\varphi}_i)\to\kappa_j\pi^2\delta_{ij}.
\end{aligned}
\end{align}
Since $E_N(\ve{u}^{(N)})/h^2=(\ve{\beta}^{(N)})^{\mathsf H}\ve{K}_N\ve{\beta}^{(N)}$, the claim follows.
\end{proof}

In Lemmas~\ref{lem:limit} and~\ref{lem:test}, frequencies away from the peaks enter only through the bounds of Lemma~\ref{lem:cmp}(b). This is why the behavior of $g$ away from its maxima cannot affect the leading term.

\subsection{Conclusion of the Proof}\label{sec:concl}
We now prove parts~(a) and~(b) of Theorem~\ref{thm:main}; part~(c) was already derived from part~(b) after the statement of the theorem. For $\mu\in\mathbb R$, let $\mathcal G(\mu)$ be the span of the elements $\ve{e}^{(q,m)}$ with $a_qm^2\pi^2=\mu$; it is nonzero only if $\mu=\kappa_j\pi^2$ for some $j$.

\emph{Upper bound:} We use the Courant--Fischer theorem~\cite[Sec.~4.2]{Horn-Johnson-12}, which states that for a Hermitian matrix $\ve{R}$, $\lambda_J(\ve{R})$ is the maximum, over all $J$-dimensional subspaces $\mathcal V$, of $\min\{\ve{u}^{\mathsf H}\ve{R}\ve{u}\colon \ve{u}\in\mathcal V,\ \norm{\ve{u}}=1\}$. Fix $J$, and let $\ve{G}_N$ and $\ve{K}_N$ be the $J\times J$ matrices in \eqref{eq:trial}. Since $\ve{G}_N\to\ve{I}$, $\dim\mathcal V_J=J$ for large $N$. Every $\ve{u}\in\mathcal V_J$ can be written as $\ve{u}=\sum_j\beta_j\ve{\varphi}_j$, with $\norm{\ve{u}}^2=\ve{\beta}^{\mathsf H}\ve{G}_N\ve{\beta}$ and $E_N(\ve{u})=h^2\ve{\beta}^{\mathsf H}\ve{K}_N\ve{\beta}$. As $\ve{G}_N\to\ve{I}$ and $\ve{K}_N\to\mathrm{diag}(\kappa_1\pi^2,\dots,\kappa_J\pi^2)$, $E_N(\ve{u})/(h^2\norm{\ve{u}}^2)\leq\kappa_J\pi^2+o(1)$, uniformly in $\ve{u}\in\mathcal V_J\setminus\{0\}$. Since $E_N(\ve{u})=M-\ve{u}^{\mathsf H}\ve{R}_N\ve{u}$ for unit $\ve{u}$, the Courant--Fischer theorem with $\mathcal V=\mathcal V_J$ gives $\limsup(M-\lambda_J)/h^2\leq\kappa_J\pi^2$; in particular, $M-\lambda_J=O(h^2)$.

\emph{Limit equation:} Fix $j$, let $\ve{v}^{(N)}$ be unit eigenvectors for $\lambda_j$, and note that $E_N(\ve{v}^{(N)})=M-\lambda_j=O(h^2)$. Pass to a subsequence along which $(M-\lambda_j)/h^2\to\mu$ and, by Lemma~\ref{lem:limit}, the functions $\ve{f}_N$ of $\ve{v}^{(N)}$ converge to some $\ve{f}$. Since $\ve{R}_N\ve{v}^{(N)}=\lambda_j\ve{v}^{(N)}$, we have $B_N(\ve{v}^{(N)},\ve{\varphi}^{(q,m)})=(M-\lambda_j)\ip{\ve{v}^{(N)}}{\ve{\varphi}^{(q,m)}}$. Dividing by $h^2$ and applying Lemma~\ref{lem:test}(b) to both sides,
\begin{align} \label{eq:limeq}
a_qm^2\pi^2\ip{f^q}{\psi_m}=\mu\ip{f^q}{\psi_m}\quad\text{for all }q,m.
\end{align}
This is the weak form of the eigenvalue problem $-a_q(f^q)''=\mu f^q$, $f^q(0)=f^q(1)=0$: the coefficient of $\ve{f}$ along $\ve{e}^{(q,m)}$ vanishes unless $a_qm^2\pi^2=\mu$, so $\ve{f}\in\mathcal G(\mu)$. Since $\norm{\ve{f}}=1$ by Lemma~\ref{lem:limit}(b), $\mathcal G(\mu)\neq\{0\}$.

\emph{Part (a):} Fix $j$, let $\ve{v}_1,\dots,\ve{v}_j$ be orthonormal eigenvectors for $\lambda_1,\dots,\lambda_j$, and choose a subsequence along which $(M-\lambda_j)/h^2$ tends to its $\liminf$, and, for each $i\leq j$, $(M-\lambda_i)/h^2\to\mu_i$ and the functions $\ve{f}_N$ of $\ve{v}_i$ converge to some $\ve{f}_i$. The $\ve{f}_i$ are orthonormal by Lemma~\ref{lem:limit}(b), and $\ve{f}_i\in\mathcal G(\mu_i)$ with $\mu_i\leq\mu_j$ by \eqref{eq:limeq}. They therefore lie in the span of the elements $\ve{e}^{(q,m)}$ with $a_qm^2\pi^2\leq\mu_j$, whose dimension is the number of indices $i$ with $\kappa_i\pi^2\leq\mu_j$. Hence $\kappa_j\pi^2\leq\mu_j=\liminf(M-\lambda_j)/h^2$, which, together with the upper bound, proves~\eqref{eq:eigval}.

\emph{Part (b):} Let $\kappa_J<\kappa_{J+1}$. By part~(a), $\lambda_J>\lambda_{J+1}$ for large $N$, so $\mathcal Q_{N,J}$ is well defined. Let $\ve{v}_1,\dots,\ve{v}_J$ be orthonormal eigenvectors for $\lambda_1,\dots,\lambda_J$, fix $j\leq J$, and pass to a subsequence along which the functions $\ve{f}_N$ of $\ve{v}_j$ converge to some $\ve{f}_j$. By part~(a) and \eqref{eq:limeq}, $\ve{f}_j\in\mathcal G(\kappa_j\pi^2)$, which is contained in the span of $\ve{e}^{(p_i,m_i)}$, $i\leq J$, because $\kappa_J<\kappa_{J+1}$. Write $\ve{f}_j=\sum_{i\leq J}\beta_i\ve{e}^{(p_i,m_i)}$, so that $\norm{\ve{\beta}}=\norm{\ve{f}_j}=1$ by Lemma~\ref{lem:limit}(b). By Lemma~\ref{lem:test}(b), $\ve{t}_N:=(\ip{\ve{v}_j}{\ve{\varphi}_i})_{i\leq J}\to\ve{\beta}$. The orthogonal projection of $\ve{v}_j$ onto $\mathcal V_J$ is $\sum_ic_i\ve{\varphi}_i$ with $\ve{G}_N\ve{c}=\ve{t}_N$, so $\norm{\ve{P}_{\mathcal V_J}\ve{v}_j}^2=\ve{t}_N^{\mathsf H}\ve{G}_N^{-1}\ve{t}_N\to1$ and $\dist(\ve{v}_j,\mathcal V_J)\to0$ along the subsequence. As every subsequence has such a further subsequence, this holds for the whole sequence. For a unit $\ve{u}=\sum_j\alpha_j\ve{v}_j\in\mathcal Q_{N,J}$, Cauchy--Schwarz gives $\dist(\ve{u},\mathcal V_J)^2\leq\sum_{j\leq J}\dist(\ve{v}_j,\mathcal V_J)^2$, so $\sup_{\ve{u}}\dist(\ve{u},\mathcal V_J)\to0$. Since $\mathcal Q_{N,J}$ and $\mathcal V_J$ have the same dimension, this supremum equals $\norm{\ve{P}_{\mathcal Q_{N,J}}-\ve{P}_{\mathcal V_J}}$~\cite[Sec.~2.6]{Golub-Vanloan-96}.
\hfill$\square$

\begin{remark}\label{rem:ar1}
For a single peak, the comparison argument of~\cite{Bottcher-Grudsky-Maksimenko-Unterberger-09} also works under \eqref{eq:quad} if the parabola is replaced by a white floor plus the spectrum of a first-order autoregressive process, whose covariance matrix has a tridiagonal inverse~\cite{Kac-Murdock-Szego-53}; the eigenvectors then follow from the gaps between consecutive eigenvalues. This route, however, does not extend to Theorem~\ref{thm:main}, whose eigenvalues cluster whenever two of the numbers $a_pm^2$ coincide.
\end{remark}

\subsection{Proof of Proposition~\ref{prop:taper}}\label{sec:proofprop}
For $p=1,\dots,P$, let $\ve{\phi}_p$ have entries $\sqrt h\,f(kh)e^{ik\omega_p}$, $k=1,\dots,N$, so that $\ve{u}^{(N)}=\sum_p\beta^{(N)}_p\ve{\phi}_p$. As $\ve{\beta}^{(N)}$ is bounded, it suffices to show that $\ip{\ve{\phi}_p}{\ve{\phi}_q}\to\delta_{pq}\norm{f}^2$ and $B_N(\ve{\phi}_p,\ve{\phi}_q)/h^2\to\delta_{pq}a_q\norm{f'}^2$. We follow the proof of Lemma~\ref{lem:test}, with $\psi_m$ replaced by $f$ and $\ve{\varphi}^{(q,m)}$ by $\ve{\phi}_q$; two properties of $\psi_m$ used there must be replaced.

First, $\psi_m$ is Lipschitz, whereas $f$ is only H\"older continuous, \ie, $|f(x)-f(y)|\leq\norm{f'}|x-y|^{1/2}$ by Cauchy--Schwarz. This gives $\sqrt{nh}\,f((k-l)h)=f(k/n)+O(h^{1/2})$ uniformly in $k$, and the argument of Lemma~\ref{lem:test}(a) shows that the functions $\ve{f}_N$ of $\ve{\phi}_p$ converge uniformly to the element of $L^2(0,1)^P$ with $p$-th component $f$ and other components zero. Moreover, with $v_k:=\sqrt h\,f(kh)$, so that $v_0=v_{N+1}=0$, we have $\Delta v_k=\sqrt h\int_{(k-1)h}^{kh}f'\dd x$, and hence
\begin{align} \label{eq:taperdiff}
\frac1{h^2}\sum_{k=1}^{N+1}|\Delta v_k|^2=\norm{\Pi_hf'}^2\leq\norm{f'}^2,
\end{align}
where $\Pi_hf'$ equals, on each cell $((k-1)h,kh)$, the average of $f'$ over that cell. By \eqref{eq:diff} and Lemma~\ref{lem:cmp}(b), $E_N(\ve{\phi}_p)\leq c_4h^2\norm{f'}^2=O(h^2)$, so Lemma~\ref{lem:limit}(b) gives $\ip{\ve{\phi}_p}{\ve{\phi}_q}\to\delta_{pq}\norm{f}^2$.

Second, \eqref{eq:sineloss} is replaced by \eqref{eq:taperdiff}. The operator $\Pi_h$ is an orthogonal projection on $L^2(0,1)$, and $\Pi_hz\to z$ for continuous $z$, and hence for every $z\in L^2(0,1)$ by the density in $L^2(0,1)$ of the set of continuous functions. Thus $\norm{\Pi_hf'}^2\to\norm{f'}^2$, and, with $Y:=|\xi|\hat f$, $\frac1{2\pi}\int|Y_N|^2\dd\xi\to\frac1{2\pi}\int|Y|^2\dd\xi$. With these changes, the proof of Lemma~\ref{lem:test}(b), applied with $\ve{w}^{(N)}=\ve{\phi}_p$, shows that $B_N(\ve{\phi}_p,\ve{\phi}_q)/h^2\to\frac{a_q}{2\pi}\int\xi^2\hat g_p\,\overline{\hat f}\dd\xi=a_q\ip{g_p'}{f'}$, where $g_p=\delta_{pq}f$ is the $q$-th component of the limit of the functions of $\ve{\phi}_p$. Since these limits do not depend on the subsequence, the convergence holds for the whole sequence.~$\square$

%======================================================================
\section{Proof of Corollary~\ref{cor:real}}\label{sec:proofreal}
%======================================================================

Parts~(a) and~(b) follow from Theorem~\ref{thm:main} with $P=2$, since $\kappa_2=a<4a=\kappa_3$ and $\mathcal V_2=\Span\{\ve{C},\ve{S}\}$. For part~(c), let $\ve{F}$ be the reversal matrix, $(\ve{F}\ve{w})_k=w_{N+1-k}$, and let $\ve{\Pi}_\pm=(\ve{I}\pm\ve{F})/2$ be the orthogonal projections onto the symmetric and antisymmetric vectors. Since $r$ is real and even, $\ve{F}\ve{R}_N\ve{F}=\ve{R}_N$, so $\ve{F}$ commutes with $\ve{R}_N$ and with $\ve{P}_{\mathcal Q_{N,2}}$ (this is the known fact that $\ve{R}_N$ has a basis of symmetric and antisymmetric eigenvectors~\cite{Cantoni-Butler-76,Makhoul-81}). Also, $\ve{F}$ commutes with $\ve{P}_{\mathcal V_2}$, because $\ve{F}\ve{C}=\ve{C}$ and $\ve{F}\ve{S}=-\ve{S}$ (as $s_{N+1-k}=s_k$). Hence $\ve{\Pi}_\pm\ve{P}_{\mathcal Q_{N,2}}$ and $\ve{\Pi}_\pm\ve{P}_{\mathcal V_2}$ are orthogonal projections, and, by part~(b),
\begin{align*}
\norm{\ve{\Pi}_\pm\ve{P}_{\mathcal Q_{N,2}}-\ve{\Pi}_\pm\ve{P}_{\mathcal V_2}}\leq\norm{\ve{P}_{\mathcal Q_{N,2}}-\ve{P}_{\mathcal V_2}}\to0.
\end{align*}
The projections $\ve{\Pi}_+\ve{P}_{\mathcal V_2}$ and $\ve{\Pi}_-\ve{P}_{\mathcal V_2}$ have rank one, with ranges spanned by $\ve{C}$ and $\ve{S}$. Two orthogonal projections at (spectral) distance less than one have the same rank, since otherwise the larger range contains a unit vector orthogonal to the smaller one. Thus, for large $N$, the symmetric and the antisymmetric vectors of $\mathcal Q_{N,2}$ form one-dimensional subspaces. Both are invariant under the real matrix $\ve{R}_N$, so they are spanned by real unit eigenvectors, and the convergence of the rank-one projections shows that these converge, up to a sign, to $\ve{C}/\norm{\ve{C}}$ and $\ve{S}/\norm{\ve{S}}$. Finally, $\norm{\ve{C}},\norm{\ve{S}}\to1$ by Lemma~\ref{lem:test}(a).
\hfill$\square$

A gap-based argument could in principle be applied separately to the symmetric and antisymmetric parts of $\ve{R}_N$, which are Toeplitz-plus-Hankel and Toeplitz-minus-Hankel matrices, each with a single dominant eigenvalue; this would, however, require eigenvalue asymptotics with explicit constants and gaps for these matrices, which the argument above avoids.

%One might instead try to treat the two parities separately. On the symmetric and antisymmetric vectors, $\ve{R}_N$ acts as a Toeplitz-plus-Hankel and a Toeplitz-minus-Hankel matrix of order about $N/2$, each with a single dominant eigenvalue, so a gap-based argument as in~\cite{Bottcher-Grudsky-Maksimenko-Unterberger-09} could in principle be applied to each. This would require eigenvalue asymptotics with explicit constants and gaps for these Toeplitz-plus-Hankel matrices; the argument above avoids them, since it only uses part~(b).

%======================================================================
\section{Numerical Examples}\label{sec:num}
%======================================================================

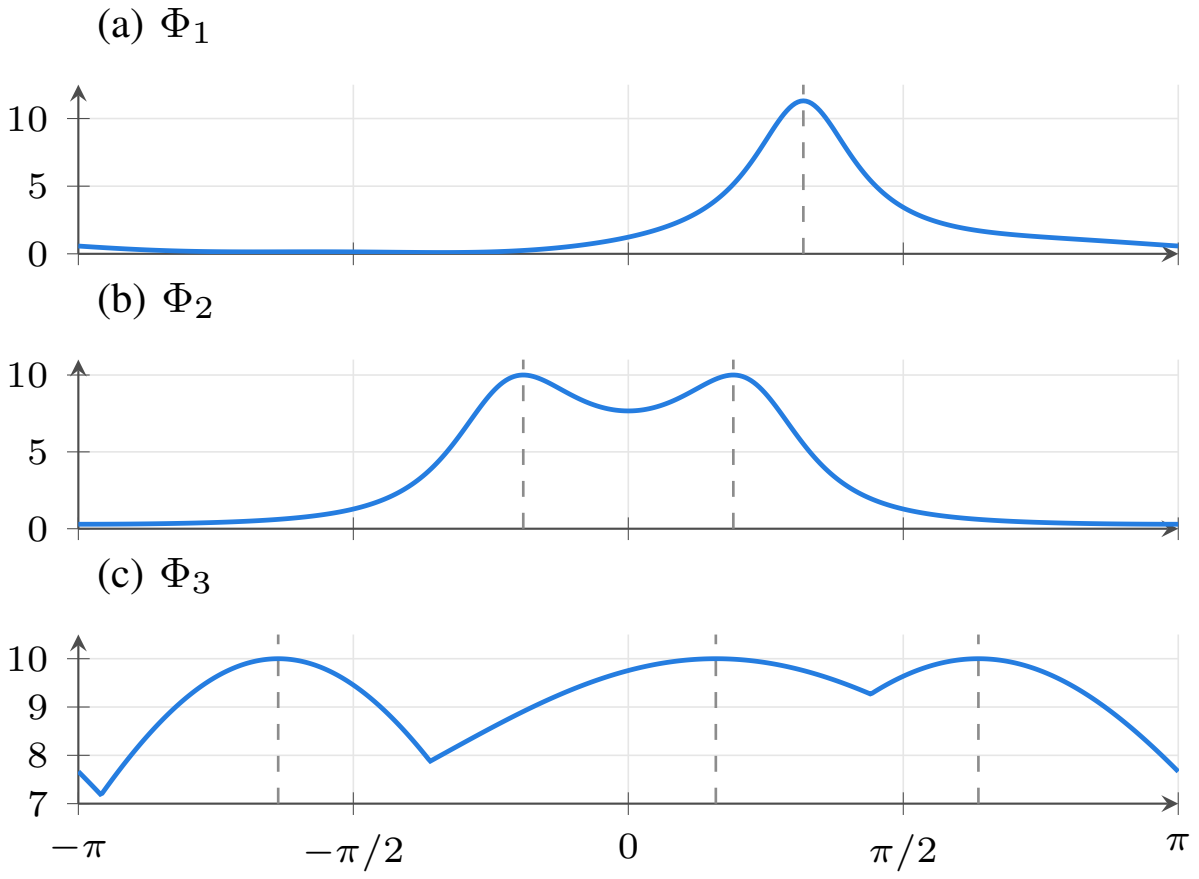
\begin{figure}[!t]
\centering
\begin{tikzpicture}
\begin{axis}[paper, name=s1, height=2.7cm,
  title={(a) $\Phi_1$},
  xmin=-pi, xmax=pi, ymin=0, ymax=12.5,
  xtick={-3.14159,-1.5708,0,1.5708,3.14159}, xticklabels={},
  ytick={0,5,10}]
\addplot[sGray, dashed, line width=0.5pt] coordinates {(1,0) (1,12.5)};
\addplot[sBlue, domain=-pi:pi, samples=400]
  {1/(1.49-1.4*cos(deg(x-1)))+0.4*sin(deg(x-1))^3+0.2*cos(deg(x-1))};
\end{axis}
\begin{axis}[paper, name=s2, height=2.7cm, at={(s1.south west)}, anchor=north west, yshift=-0.7cm,
  title={(b) $\Phi_2$},
  xmin=-pi, xmax=pi, ymin=0, ymax=11,
  xtick={-3.14159,-1.5708,0,1.5708,3.14159}, xticklabels={},
  ytick={0,5,10}]
\addplot[sGray, dashed, line width=0.5pt] coordinates {(0.6,0) (0.6,11)};
\addplot[sGray, dashed, line width=0.5pt] coordinates {(-0.6,0) (-0.6,11)};
\addplot[sBlue, domain=-pi:pi, samples=400]
  {1/((cos(deg(x))-cos(deg(0.6)))^2+0.1)};
\end{axis}
\begin{axis}[paper, name=s3, height=2.7cm, at={(s2.south west)}, anchor=north west, yshift=-0.7cm,
  title={(c) $\Phi_3$},
  xmin=-pi, xmax=pi, ymin=7, ymax=10.5,
  xtick={-3.14159,-1.5708,0,1.5708,3.14159},
  xticklabels={$-\pi$,$-\pi/2$,$0$,$\pi/2$,$\pi$},
  ytick={7,8,9,10}]
\addplot[sGray, dashed, line width=0.5pt] coordinates {(0.5,7) (0.5,10.5)};
\addplot[sGray, dashed, line width=0.5pt] coordinates {(2,7) (2,10.5)};
\addplot[sGray, dashed, line width=0.5pt] coordinates {(-2,7) (-2,10.5)};
\addplot[sBlue, domain=-pi:pi, samples=601]
  {10-min(2-2*cos(deg(x-0.5)),min(2*(2-2*cos(deg(x-2))),3*(2-2*cos(deg(x+2)))))};
\end{axis}
\end{tikzpicture}
\caption{Spectra of the numerical examples, as functions of $\omega$. Dashed lines mark the peaks $\omega_p$.}
\label{fig:spectra}
\end{figure}

In this section we consider three spectra. The first is complex and asymmetric, $\Phi_1(\omega)=|1-0.7e^{i\nu}|^{-2}+0.4\sin^3\nu+0.2\cos\nu$ with $\nu=\omega-1$; it has a single maximum at $\omega_1=1$ with $a\approx86.5$. The second is the even, autoregressive-type spectrum $\Phi_2(\omega)=1/\bigl((\cos\omega-\cos\omega_0)^2+0.1\bigr)$ with $\omega_0=0.6$, for which $M=10$ and $a=100\sin^2\omega_0\approx31.9$. The third has three peaks with unequal second derivatives, $\Phi_3(\omega)=10-\min_pa_p\bigl(2-2\cos(\omega-\omega_p)\bigr)$ with $(\omega_p,a_p)=(0.5,1)$, $(2,2)$, $(-2,3)$; Theorem~\ref{thm:main} predicts $\kappa_1,\dots,\kappa_6=1,2,3,4,8,9$. The three spectra are shown in Fig.~\ref{fig:spectra}. The autocovariances were computed from \eqref{eq:acf} by a fast Fourier transform on $2^{16}$ points.

\begin{figure}[!t]
\centering
\begin{tikzpicture}
\begin{axis}[paper, name=top,
  title={(a) $\Phi_1$: demodulated top eigenvector},
  xmin=0, xmax=65, ymin=0, ymax=0.2,
  yticklabel style={/pgf/number format/fixed},
  legend style={at={(0.5,0.04)}, anchor=south}, legend columns=1,
  xticklabels={}]
\addplot[sOrange, domain=0:65, samples=200]
  {sqrt(2/65)*sin(deg(pi*x/65))};
\addlegendentry{$s_k$}
\addplot[only marks, mark=*, mark size=0.9pt, sBlue] coordinates {(1,0.02507) (2,0.03277) (3,0.04024) (4,0.04763) (5,0.05492) (6,0.0621) (7,0.06916) (8,0.07607) (9,0.08283) (10,0.08942) (11,0.09583) (12,0.102) (13,0.108) (14,0.1138) (15,0.1194) (16,0.1247) (17,0.1298) (18,0.1345) (19,0.1391) (20,0.1433) (21,0.1472) (22,0.1509) (23,0.1542) (24,0.1572) (25,0.1599) (26,0.1623) (27,0.1644) (28,0.1661) (29,0.1675) (30,0.1685) (31,0.1692) (32,0.1695) (33,0.1695) (34,0.1692) (35,0.1685) (36,0.1675) (37,0.1661) (38,0.1644) (39,0.1623) (40,0.1599) (41,0.1572) (42,0.1542) (43,0.1509) (44,0.1472) (45,0.1433) (46,0.1391) (47,0.1345) (48,0.1298) (49,0.1247) (50,0.1194) (51,0.1138) (52,0.108) (53,0.102) (54,0.09583) (55,0.08942) (56,0.08283) (57,0.07607) (58,0.06916) (59,0.0621) (60,0.05492) (61,0.04763) (62,0.04024) (63,0.03277) (64,0.02507)};
\addlegendentry{$\mathrm{Re}\,(\bar\gamma e^{-ik\omega_1}v_k)$}
\end{axis}
\begin{axis}[paper, at={(top.south west)}, anchor=north west,
  yshift=-0.75cm,
  title={(b) $\Phi_2$: two dominant eigenvectors},
  xlabel={$k$}, xmin=0, xmax=65, ymin=-0.3, ymax=0.3,
  yticklabel style={/pgf/number format/fixed},
  legend columns=4, legend style={at={(0.5,-0.42)}, anchor=north,
    /tikz/every even column/.append style={column sep=3pt}}]
\addplot[sBlue!70, domain=0:65, samples=300, line width=0.7pt]
  {sqrt(2)*cos(deg((x-32.5)*0.6))*sqrt(2/65)*sin(deg(pi*x/65))};
\addlegendentry{$C_k$}
\addplot[only marks, mark=*, mark size=0.9pt, sBlue] coordinates {(1,0.02678) (2,0.03159) (3,0.01832) (4,-0.01293) (5,-0.05164) (6,-0.08057) (7,-0.08314) (8,-0.05157) (9,0.007978) (10,0.07596) (11,0.126) (12,0.1351) (13,0.09401) (14,0.01226) (15,-0.08334) (16,-0.1578) (17,-0.1809) (18,-0.1396) (19,-0.04412) (20,0.07401) (21,0.1728) (22,0.2148) (23,0.1817) (24,0.08217) (25,-0.05066) (26,-0.17) (27,-0.2325) (28,-0.2142) (29,-0.12) (30,0.01797) (31,0.1511) (32,0.2321) (33,0.2321) (34,0.1511) (35,0.01797) (36,-0.12) (37,-0.2142) (38,-0.2325) (39,-0.17) (40,-0.05066) (41,0.08217) (42,0.1817) (43,0.2148) (44,0.1728) (45,0.07401) (46,-0.04412) (47,-0.1396) (48,-0.1809) (49,-0.1578) (50,-0.08334) (51,0.01226) (52,0.09401) (53,0.1351) (54,0.126) (55,0.07596) (56,0.007978) (57,-0.05157) (58,-0.08314) (59,-0.08057) (60,-0.05164) (61,-0.01293) (62,0.01832) (63,0.03159) (64,0.02678)};
\addlegendentry{symmetric}
\addplot[sOrange!85, domain=0:65, samples=300, line width=0.7pt]
  {sqrt(2)*sin(deg((x-32.5)*0.6))*sqrt(2/65)*sin(deg(pi*x/65))};
\addlegendentry{$S_k$}
\addplot[only marks, mark=square*, mark size=0.8pt, sOrange] coordinates {(1,0.01599) (2,0.03893) (3,0.05827) (4,0.06179) (5,0.04138) (6,-0.001726) (7,-0.0554) (8,-0.09991) (9,-0.1153) (10,-0.09006) (11,-0.02726) (12,0.05454) (13,0.1267) (14,0.161) (15,0.1402) (16,0.06664) (17,-0.03736) (18,-0.1362) (19,-0.1933) (20,-0.1851) (21,-0.1106) (22,0.0072) (23,0.128) (24,0.2088) (25,0.2189) (26,0.1525) (27,0.03076) (28,-0.1046) (29,-0.206) (30,-0.237) (31,-0.1861) (32,-0.0702) (33,0.0702) (34,0.1861) (35,0.237) (36,0.206) (37,0.1046) (38,-0.03076) (39,-0.1525) (40,-0.2189) (41,-0.2088) (42,-0.128) (43,-0.0072) (44,0.1106) (45,0.1851) (46,0.1933) (47,0.1362) (48,0.03736) (49,-0.06664) (50,-0.1402) (51,-0.161) (52,-0.1267) (53,-0.05454) (54,0.02726) (55,0.09006) (56,0.1153) (57,0.09991) (58,0.0554) (59,0.001726) (60,-0.04138) (61,-0.06179) (62,-0.05827) (63,-0.03893) (64,-0.01599)};
\addlegendentry{antisymmetric}
\end{axis}
\end{tikzpicture}
\caption{Dominant eigenvectors for $N=64$. (a) Spectrum $\Phi_1$: the
demodulated top eigenvector and the half-sine envelope. (b) Spectrum
$\Phi_2$: the symmetric and antisymmetric eigenvectors for $\lambda_1$
and $\lambda_2$ (markers, signs aligned), and the vectors $\ve{C}$ and $\ve{S}$
of \eqref{eq:CS} (lines). For this $N$, the antisymmetric eigenvector
belongs to $\lambda_1$.}
\label{fig:vec}
\end{figure}
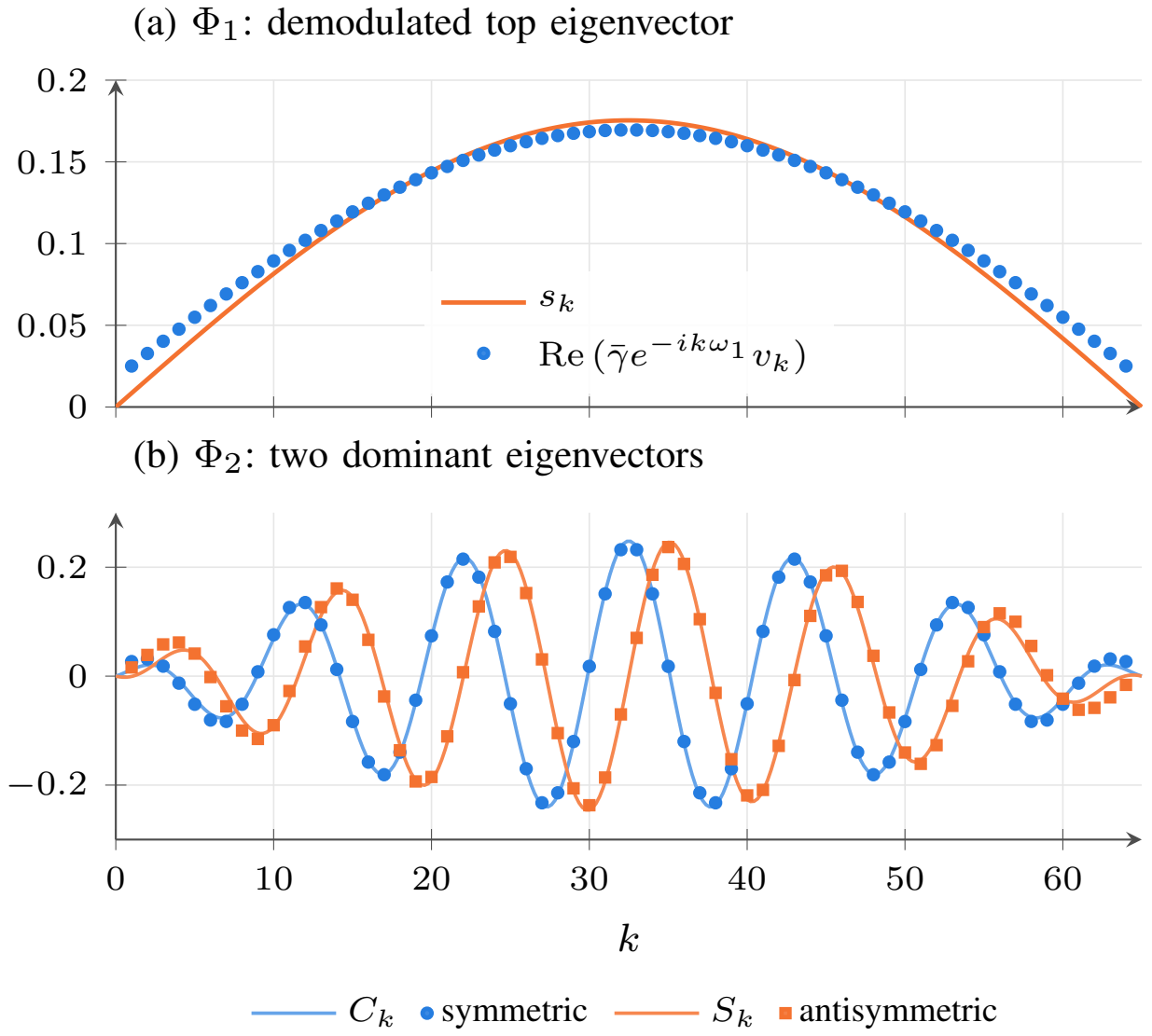

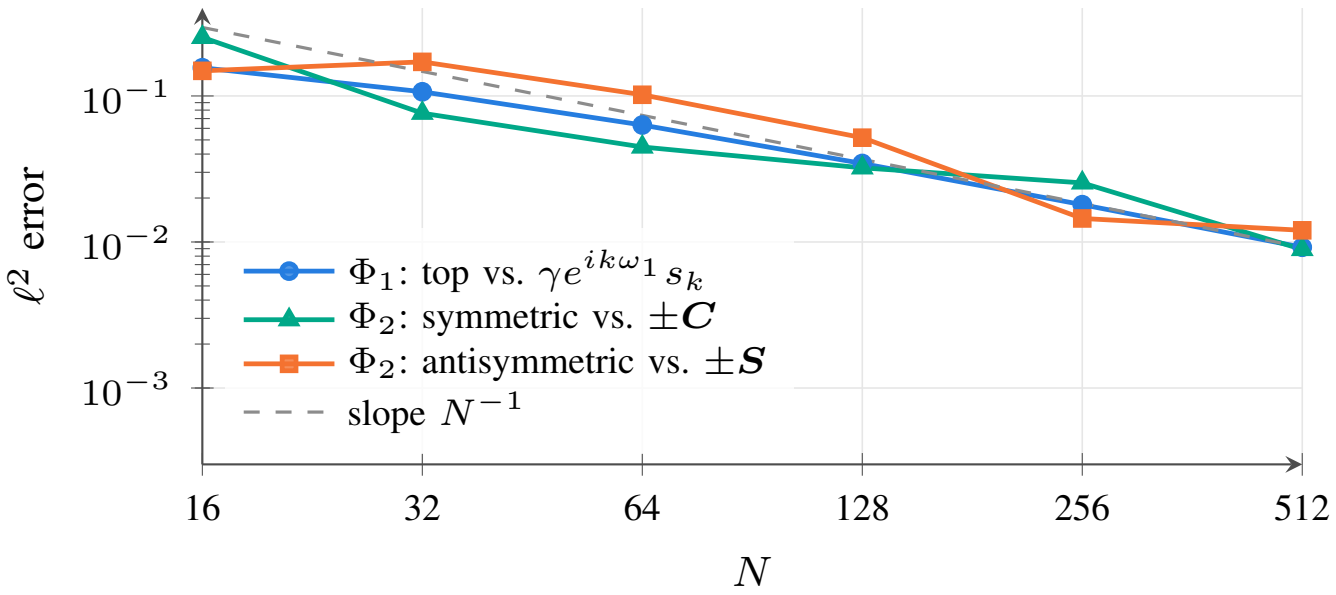
\begin{figure}[!t]
\centering
\begin{tikzpicture}
\begin{axis}[paper, height=4.6cm,
  xmode=log, ymode=log, log basis x=2,
  xtick={16,32,64,128,256,512}, xticklabels={16,32,64,128,256,512},
  minor tick num=0, xlabel={$N$}, ylabel={$\ell^2$ error},
  ymin=3e-4, ymax=0.4, ytick={1e-3,1e-2,1e-1},
  legend style={at={(0.02,0.02)}, anchor=south west, font=\scriptsize,
    row sep=-2pt, fill opacity=0.8}]
\addplot[sBlue, mark=*, mark size=1.4pt] coordinates {(16,0.156) (32,0.1068) (64,0.06325) (128,0.03449) (256,0.01801) (512,0.009202)};
\addlegendentry{$\Phi_1$: top vs.\ $\gamma e^{ik\omega_1}s_k$}
\addplot[sAqua, mark=triangle*, mark size=1.6pt] coordinates {(16,0.2519) (32,0.07619) (64,0.04472) (128,0.0322) (256,0.02539) (512,0.008889)};
\addlegendentry{$\Phi_2$: symmetric vs.\ $\pm \ve{C}$}
\addplot[sOrange, mark=square*, mark size=1.3pt] coordinates {(16,0.1486) (32,0.1712) (64,0.1019) (128,0.05179) (256,0.01449) (512,0.01202)};
\addlegendentry{$\Phi_2$: antisymmetric vs.\ $\pm \ve{S}$}
\addplot[sGray, dashed, line width=0.6pt] coordinates {(16,0.2945) (32,0.1472) (64,0.07362) (128,0.03681) (256,0.0184) (512,0.009202)};
\addlegendentry{slope $N^{-1}$}
\end{axis}
\end{tikzpicture}
\caption{Distance between the dominant eigenvectors and their limits. The dashed line shows the slope $N^{-1}$ for reference only.}
\label{fig:err}
\end{figure}

Fig.~\ref{fig:vec} shows the dominant eigenvectors of $\Phi_1$ and $\Phi_2$ for $N=64$, and Fig.~\ref{fig:err} their distances to the limits in Corollaries~\ref{cor:single} and~\ref{cor:real}. For $N\geq32$ these distances decrease at a rate close to $N^{-1}$; note that this is just an empirical observation, as Theorem~\ref{thm:main} gives no rate. Table~\ref{tab:eig} lists the normalized eigenvalue gaps, which approach $\kappa_j$. Convergence is slow when a peak is sharp, since \eqref{eq:quad} is then accurate only over a narrow band. For $\Phi_2$ the eigenvector of $\lambda_1$ alternates between the cosine and the sine type as $N$ varies, and the third and fourth eigenvalues approach the values predicted for the envelope $\ve{s}^{(2)}$. For $\Phi_3$ the first six eigenvectors are, in order, sinusoids at $\omega_1$, $\omega_2$, and $\omega_3$ with envelope $\ve{s}^{(1)}$, at $\omega_1$ with envelope $\ve{s}^{(2)}$, at $\omega_2$ with envelope $\ve{s}^{(2)}$, and at $\omega_1$ with envelope $\ve{s}^{(3)}$: their distances to these limits at $N=512$ are $0.005$, $0.011$, $0.014$, $0.015$, $0.048$, and $0.049$.

\emph{Signal design:} Let $G(z)=1/(1-1.6\cos(0.8)\,z^{-1}+0.64\,z^{-2})$, with poles at $0.8e^{\pm0.8i}$. The spectrum $\Psi=|G|^2$ is even and peaks at $\omega_0=\arccos(1.64\cos(0.8)/1.6)\approx0.775$, with $M\approx15.0$ and $a\approx282$. A unit-energy signal $\ve{u}$ maximizing $\ve{u}^{\mathsf T}\ve{T}_N(\Psi)\ve{u}$ is both the probing signal that maximizes the energy received through the channel $G$ and, with $G$ multiplied by an unknown gain $\theta$, the input that maximizes the Fisher information about $\theta$. Table~\ref{tab:input} compares the relative loss $(M-\ve{u}^{\mathsf T}\ve{T}_N(\Psi)\ve{u})/M$ of several signals. The sinusoid with half-sine envelope~\eqref{eq:closedform} is shown for phase $\alpha=0.7$; the values for $\alpha=0$ (the vector $\ve{C}$) and $\alpha=\pi/2$ (the vector $\ve{S}$) differ from it by less than $2\%$ of the loss for $N \geq 32$. Its loss approaches that of the optimal signal and the prediction $a\pi^2/(M(N+1)^2)$; its excess over the optimal loss, relative to the latter, is about $13\%$, $7.5\%$, $3\%$, and $1.8\%$ for $N=64$, $128$, $256$, and $512$, which suggests a decay roughly as $N^{-1}$ (this is again an empirical observation). The same sinusoid with a Hann envelope also loses power at rate $N^{-2}$, but about $35\%$ more for large $N$, close to the factor $4/3$ predicted in Section~\ref{sec:app}. The truncated sinusoid loses power at rate $N^{-1}$; at $N=512$ its loss is about twelve times larger than that of the half-sine envelope.

\emph{Estimated covariance:} To illustrate the discussion in Section~\ref{sec:app}, we considered $\Phi_2$, with a broad peak ($a\approx31.9$), and the spectrum $\Psi$ of the signal design example, with a sharp peak ($a\approx282$), for $N=128$ and in two settings: $K$ independent real Gaussian snapshots of length $N$, and a single record of length $KN$, \ie, with the same number of samples, from which $\ve{R}_N$ is estimated by the biased sample autocovariance, yielding a Toeplitz matrix. From each estimate $\hat{\ve{R}}_N$ we computed its top eigenvector and the vector~\eqref{eq:closedform} with $\alpha=0.7$ at the frequency $\hat\omega_0$ that maximizes the half-sine tapered periodogram $\ve{u}(\omega)^{\mathsf T}\hat{\ve{R}}_N\ve{u}(\omega)$ on a grid of $4000$ points in $(0,\pi)$; in the snapshot setting, we also computed the top eigenvector of the sample covariance with its diagonals averaged. Table~\ref{tab:est} reports the median, over $1000$ trials, of the true relative loss $(M-\ve{u}^{\mathsf T}\ve{R}_N\ve{u})/M$. The top eigenvector of the sample covariance is far from optimal even for $K=64N$, where its loss is about $15$ and $2.3$ times the optimal value for $\Phi_2$ and $\Psi$. The comparison with Toeplitz-structured estimates is more nuanced. For $\Phi_2$, \eqref{eq:closedform} has the lowest median loss in every case. For $\Psi$, it is better for $K\leq4N$, but not for $K\geq16N$: there the structured eigenvectors approach the optimum, whereas \eqref{eq:closedform} cannot go below its loss with the true $\omega_0$, which for this sharp peak still exceeds the optimal loss by about $8\%$ at $N=128$ (Table~\ref{tab:input}). A more accurate frequency estimator, \eg, a parametric or interpolated one, could be expected to reduce the loss of~\eqref{eq:closedform} further, since, for small errors, this loss increases with the frequency error; we used the simplest estimator on purpose. The losses also vary considerably between trials. For $\Phi_2$ with $K=N$ snapshots, for example, the interquartile range of the loss of~\eqref{eq:closedform} is $[0.64,5.85]\%$, against $[1.80,5.03]\%$ for the diagonal-averaged eigenvector: the closed form is more often close to optimal, but errors in $\hat\omega_0$ for this broad peak give it a heavier upper tail. The results for $N=64$ are similar; they, together with the quartiles, are reported in the supplementary material. The code that reproduces all numerical results is provided as supplementary material.

\begin{table}[!b]
\caption{Normalized Eigenvalue Gaps $(M-\lambda_j)(N+1)^2/(a\pi^2)$
($a=1$ for $\Phi_3$)}
\label{tab:eig}
\centering
\footnotesize
\setlength{\tabcolsep}{3.5pt}
\begin{tabular}{@{}llccccccc@{}}
\toprule
& $N$ & 16 & 32 & 64 & 128 & 256 & 512 & $\kappa_j/a$\\
\midrule
$\Phi_1$ & $\lambda_1$ & 0.54 & 0.73 & 0.86 & 0.93 & 0.96 & 0.98 & 1\\
 & $\lambda_2$ & 1.57 & 2.56 & 3.28 & 3.66 & 3.84 & 3.92 & 4\\
\midrule
$\Phi_2$ & $\lambda_1$ & 0.52 & 0.72 & 0.86 & 0.94 & 0.96 & 0.98 & 1\\
 & $\lambda_2$ & 0.71 & 0.84 & 0.91 & 0.95 & 0.98 & 0.99 & 1\\
 & $\lambda_3$ & 1.58 & 2.56 & 3.31 & 3.73 & 3.82 & 3.91 & 4\\
 & $\lambda_4$ & 1.85 & 3.05 & 3.56 & 3.74 & 3.93 & 3.97 & 4\\
& type of $\ve{v}_1$ & cos & sin & sin & cos & cos & sin & \\
\midrule
$\Phi_3$ & $\lambda_1$ & 0.86 & 0.93 & 0.97 & 0.98 & 0.99 & 1.00 & 1\\
 & $\lambda_2$ & 1.68 & 1.81 & 1.89 & 1.95 & 1.97 & 1.99 & 2\\
 & $\lambda_3$ & 2.51 & 2.72 & 2.86 & 2.93 & 2.96 & 2.98 & 3\\
 & $\lambda_4$ & 3.46 & 3.76 & 3.88 & 3.94 & 3.97 & 3.98 & 4\\
 & $\lambda_5$ & 6.57 & 7.21 & 7.49 & 7.78 & 7.88 & 7.94 & 8\\
 & $\lambda_6$ & 7.93 & 8.32 & 8.81 & 8.85 & 8.93 & 8.97 & 9\\
\bottomrule
\end{tabular}
\end{table}

\begin{table}[!t]
\caption{Relative Loss (\%) of Unit-Energy Signals in the
Signal Design Example}
\label{tab:input}
\centering
\footnotesize
\setlength{\tabcolsep}{3.5pt}
\begin{tabular}{@{}lcccccc@{}}
\toprule
$N$ & 16 & 32 & 64 & 128 & 256 & 512\\
\midrule
Optimal (top eigenvector) & 22.1 & 9.51 & 3.25 & 0.958 & 0.263 & 0.0681\\
Half-sine envelope, $\alpha=0.7$ & 26.6 & 11.3 & 3.67 & 1.03 & 0.271 & 0.0693\\
Hann envelope, $\alpha=0.7$ & 32.0 & 14.8 & 5.07 & 1.43 & 0.371 & 0.0938\\
Truncated sinusoid & 27.0 & 13.9 & 6.92 & 3.33 & 1.64 & 0.803\\
$a\pi^2/(M(N+1)^2)$ & 64.2 & 17.0 & 4.39 & 1.12 & 0.281 & 0.0705\\
\bottomrule
\end{tabular}
\end{table}

\begin{table}[!t]
\caption{Median Relative Loss (\%) of Vectors Computed from Estimated
Covariances, $N=128$}
\label{tab:est}
\centering
\footnotesize
\setlength{\tabcolsep}{3.5pt}
\begin{tabular}{@{}lccccc@{}}
\toprule
$K/N$ & $1/4$ & $1$ & $4$ & $16$ & $64$\\
\midrule
\multicolumn{6}{@{}l}{$\Phi_2$ (optimal $0.177$; \eqref{eq:closedform} with true $\omega_0$: $0.183$)}\\
\quad\emph{$K$ snapshots:} sample eigenvector & 18.6 & 13.9 & 9.10 & 5.39 & 2.67\\
\quad\phantom{\emph{$K$ snapshots:}} diagonal-averaged & 5.20 & 3.04 & 1.76 & 0.97 & 0.57\\
\quad\phantom{\emph{$K$ snapshots:}} \eqref{eq:closedform} with $\hat\omega_0$ & 3.64 & 2.05 & 1.14 & 0.68 & 0.44\\
\quad\emph{One record:} Toeplitz eigenvector & 2.87 & 1.74 & 1.08 & 0.71 & 0.40\\
\quad\phantom{\emph{One record:}} \eqref{eq:closedform} with $\hat\omega_0$ & 2.09 & 1.21 & 0.74 & 0.50 & 0.31\\
\midrule
\multicolumn{6}{@{}l}{$\Psi$ (optimal $0.958$; \eqref{eq:closedform} with true $\omega_0$: $1.030$)}\\
\quad\emph{$K$ snapshots:} sample eigenvector & 26.4 & 17.0 & 9.27 & 4.44 & 2.21\\
\quad\phantom{\emph{$K$ snapshots:}} diagonal-averaged & 6.35 & 4.06 & 2.43 & 1.38 & 1.07\\
\quad\phantom{\emph{$K$ snapshots:}} \eqref{eq:closedform} with $\hat\omega_0$ & 4.73 & 2.97 & 2.06 & 1.43 & 1.20\\
\quad\emph{One record:} Toeplitz eigenvector & 4.71 & 2.89 & 1.73 & 1.18 & 1.02\\
\quad\phantom{\emph{One record:}} \eqref{eq:closedform} with $\hat\omega_0$ & 3.35 & 2.00 & 1.44 & 1.17 & 1.07\\
\bottomrule
\end{tabular}
\end{table}

%======================================================================
\section{Concluding Remarks}\label{sec:concl2}
%======================================================================

When the spectrum of a stationary process attains its maximum at finitely many frequencies, the dominant eigenvectors of the covariance matrix of a long block are, to leading order, sinusoids at the peaks with sine envelopes, ordered by the numbers $a_pm^2$. These envelopes are the sine tapers of multitaper spectral estimation, instead of the rectangular envelopes suggested by the circulant approximation. For a real narrowband process this gives a cosine and a sine with the same half-sine envelope, and any phase is asymptotically optimal, which yields closed-form eigenfilters, probing signals, and inputs for identification. Because the dominant eigenvalues cluster within $O(N^{-2})$, eigenvectors of estimated covariance matrices are sensitive to estimation errors. In our experiments, the closed form, which needs only an estimate of the peak frequency, was markedly better than the eigenvector of the sample covariance, and better than the eigenvector of a Toeplitz-structured estimate when data were scarce or the peak was broad; with abundant data and a sharp peak, the structured eigenvector was slightly better. Our proof obtains the envelopes by passing to the limit in the eigenvalue equation itself, after splitting the weight vector into one baseband component per peak by a bank of notch filters, and it does not rely on a separation between eigenvalues.

Two questions remain open. The first is the rate of convergence: for a single peak, rates are available under the stronger hypotheses of~\cite{Bottcher-Grudsky-Maksimenko-Unterberger-09}, and even the next term of the eigenvalue expansion is known for smooth even symbols~\cite{Widom-58}, while our numerical results suggest eigenvector errors of order $N^{-1}$ for smooth symbols. The second concerns peaks of slightly different heights, as for two narrowband sources of nearly equal power. If a second peak is lower than $M$ by an amount comparable to $a\pi^2/N^2$, its first sinusoid can still appear among the dominant eigenvectors for moderate $N$, whereas for fixed heights and $N\to\infty$ it drops out; a description that is uniform in the height difference would cover this transition.

%Two directions seem worth pursuing. The first is the speed of convergence: for a single peak, rates are available under the stronger hypotheses of~\cite{Bottcher-Grudsky-Maksimenko-Unterberger-09}, and the numerical results suggest errors of order $N^{-1}$ for smooth symbols. The second concerns peaks of slightly different heights. Assumption~\ref{ass:A} requires all peaks to reach exactly the same value $M$. If a second peak is lower than $M$ by an amount comparable to $a\pi^2/N^2$, the loss of its first sinusoid is comparable to that of the main peak, so for moderate $N$ it can still appear among the dominant eigenvectors, whereas for fixed heights and $N\to\infty$ it drops out. A description that is uniform in the height difference would cover this transition.

%======================================================================
\section*{Appendix: Facts from Analysis}
%======================================================================

For convenience, we collect the facts from analysis used in the proofs.

\emph{A1 (Fourier transform)~\cite[Ch.~9]{Rudin87}:} For $f,\tilde f\in L^2(\mathbb R)$, Plancherel's identity $\int f\overline{\tilde f}\dd x=\frac1{2\pi}\int\hat f\,\overline{\hat{\tilde f}}\dd\xi$ holds. Moreover, $\xi\hat f(\xi)$ is square integrable if and only if $f$ has a square-integrable weak derivative $f'$, in which case $\widehat{f'}(\xi)=i\xi\hat f(\xi)$.

\emph{A2 (Arzel\`a--Ascoli)~\cite[Th.~7.25]{Rudin-76}:} A uniformly bounded and equicontinuous sequence of functions on $[0,1]$ has a uniformly convergent subsequence.

\emph{A3 (Fatou's lemma)~\cite[Ch.~1]{Rudin87}:} If $F_n\geq0$ are measurable and $F_n\to F$ pointwise, then $\int F\leq\liminf\int F_n$.

\emph{A4 (Weak and strong convergence in $L^2(\mathbb R)$):} Write $\ip{X}{Y}_{L^2}=\int X\bar Y\dd\xi$.
\begin{enumerate}
\item[(a)] If $\norm{X_N}_{L^2}\leq K$, $X\in L^2(\mathbb R)$, and $X_N\to X$ uniformly on bounded intervals, then $X_N\to X$ weakly. Indeed, given $Z\in L^2(\mathbb R)$ and $\epsilon>0$, choose $l$ with $\int_{|\xi|>l}|Z|^2\dd\xi<\epsilon^2$. By Cauchy--Schwarz, $|\ip{X_N-X}{Z}_{L^2}|\leq\sup_{|\xi|\leq l}|X_N-X|\sqrt{2l}\norm{Z}_{L^2}+(K+\norm{X}_{L^2})\epsilon$, whose $\limsup$ is at most $(K+\norm{X}_{L^2})\epsilon$.
\item[(b)] If $Y_N\to Y$ weakly and $\norm{Y_N}_{L^2}\to\norm{Y}_{L^2}$, then $\norm{Y_N-Y}_{L^2}^2=\norm{Y_N}_{L^2}^2+\norm{Y}_{L^2}^2-2\,\mathrm{Re}\ip{Y_N}{Y}_{L^2}\to0$.
\item[(c)] If $X_N\to X$ weakly with $\norm{X_N}_{L^2}\leq K$, and $Y_N\to Y$ strongly, then $\ip{X_N}{Y_N}_{L^2}=\ip{X_N}{Y}_{L^2}+\ip{X_N}{Y_N-Y}_{L^2}\to\ip{X}{Y}_{L^2}$, since the last term is at most $K\norm{Y_N-Y}_{L^2}$.
\end{enumerate}

\emph{A5 (Sine series):} The functions $\psi_m(x)=\sqrt2\sin(m\pi x)$, $m\geq1$, form an orthonormal basis of $L^2(0,1)$~\cite[Ch.~4]{Rudin87}, and so do the functions $1$ and $\sqrt2\cos(m\pi x)$, $m\geq1$. If $f\colon[0,1] \to \mathbb{C}$ is continuous with $f(0)=f(1)=0$ and $f'\in L^2(0,1)$, integration by parts gives $\int_0^1f'\dd x=0$ and $\ip{f'}{\sqrt2\cos(m\pi\cdot)}=m\pi\ip{f}{\psi_m}$, so Parseval's identity yields $\norm{f'}^2=\sum_mm^2\pi^2|\ip{f}{\psi_m}|^2$.

\emph{A6 (Courant--Fischer)~\cite[Sec.~4.2]{Horn-Johnson-12}:} For a Hermitian matrix $\ve{R}$, $\lambda_J(\ve{R})=\max_{\dim\mathcal V=J}\min\{\ve{u}^{\mathsf H}\ve{R}\ve{u}\colon\ve{u}\in\mathcal V,\ \norm{\ve{u}}=1\}$.

\emph{A7 (Distance between subspaces)~\cite[Sec.~2.6]{Golub-Vanloan-96}:} If $\mathcal Q$ and $\mathcal V$ are subspaces of $\mathbb C^N$ of equal dimension, then $\norm{\ve{P}_{\mathcal Q}-\ve{P}_{\mathcal V}}=\sup\{\dist(\ve{u},\mathcal V)\colon\ve{u}\in\mathcal Q,\ \norm{\ve{u}}=1\}$.

\emph{A8 (Davis--Kahan)~\cite{Davis-Kahan-70},~\cite[Th.~2]{Yu-Wang-Samworth-15}:} Let $\ve{R}$ and $\hat{\ve{R}}$ be real symmetric, let $\delta_J=\lambda_J(\ve{R})-\lambda_{J+1}(\ve{R})>0$, and let $\ve{\Theta}$ be the diagonal matrix of principal angles between their dominant $J$-dimensional eigenspaces. Then $\norm{\sin\ve{\Theta}}_F\leq2\min(\sqrt J\norm{\hat{\ve{R}}-\ve{R}},\norm{\hat{\ve{R}}-\ve{R}}_F)/\delta_J$; in particular, the sine of the largest principal angle is at most $2\sqrt J\,\norm{\hat{\ve{R}}-\ve{R}}/\delta_J$.

%======================================================================
\section*{Acknowledgment}
%======================================================================

During the preparation of this work the author used Claude (Anthropic) in order to check and rewrite proofs, create the numerical examples, and improve the language of the manuscript. After using this tool, the author reviewed and edited the content as needed, and takes full responsibility for the content of the publication.

\bibliographystyle{IEEEtran}
\bibliography{cristian.bib}

@Book{Golub-Vanloan-96,
  author    = {G. Golub and C. {Van {L}oan}},
  publisher = {Johns Hopkins University Press},
  title     = {Matrix Computations, 3rd Edition},
  year      = {1996},
}

@Book{Goodwin-Payne-77,
  author    = {G. C. Goodwin and R. L. Payne},
  publisher = {Academic Press},
  title     = {Dynamic System Identification: Experiment Design and Data Analysis},
  year      = {1977},
}

@Book{Grenander&Szego:58,
  author    = {U. Grenander and G. Szeg\"o},
  publisher = {University of {C}alifornia {P}ress},
  title     = {Toeplitz Forms and their Applications},
  year      = {1958},
}

@Book{Ljung:99,
  Title                    = {System Identification: Theory for the User, 2nd Edition},
  Author                   = {L. Ljung},
  Publisher                = {Prentice Hall},
  Year                     = {1999}
}

@Article{Mehra:74a,
  author  = {R. K. Mehra},
  journal = {IEEE Transactions on Automatic Control},
  title   = {Optimal Input Signals for Parameter Estimation in Dynamic Systems -- Survey and New Results},
  year    = {1974},
  pages   = {753--768},
  volume  = {19(6)},
}

@Article{Mehra:74b,
  author  = {R. K. Mehra},
  journal = {IEEE Transactions on Automatic Control},
  title   = {Optimal Inputs for Linear System Identification},
  year    = {1974},
  pages   = {192--200},
  volume  = {19(3)},
}

@Book{Rudin87,
  author    = {W. Rudin},
  publisher = {McGraw-Hill},
  title     = {Real and Complex Analysis, 3rd Edition},
  year      = {1987},
}

@Book{Rudin-76,
  Title                    = {Principles of Mathematical Analysis, 3rd Edition},
  Author                   = {W. Rudin},
  Publisher                = {McGraw-Hill},
  Year                     = {1976}
}

@Book{Stoica-Moses-05,
  author    = {P. Stoica and R. Moses},
  publisher = {Prentice Hall},
  title     = {Spectral Analysis of Signals},
  year      = {2005},
}

@Book{Horn-Johnson-12,
  author    = {R. A Horn and C. R. Johnson},
  publisher = {Cambridge University Press},
  title     = {Matrix Analysis, 2nd Ed.},
  year      = {2012},
}

@Article{Vaidyanathan-Nguyen-87,
  author  = {P. P. Vaidyanathan and T. Q. Nguyen},
  journal = {IEEE Transactions on Circuits and Systems},
  title   = {Eigenfilters: A New Approach to Least-Squares {FIR} Filter Design and Applications Including {Nyquist} Filters},
  year    = {1987},
  number  = {1},
  pages   = {11--23},
  volume  = {34},
}

@Article{Gray-06,
  author  = {R. M. Gray},
  journal = {Foundations and Trends in Communications and Information Theory},
  title   = {Toeplitz and Circulant Matrices: A Review},
  year    = {2006},
  number  = {3},
  pages   = {155--239},
  volume  = {2},
}

@Article{Kac-Murdock-Szego-53,
  author  = {M. Kac and W. L. Murdock and G. Szeg\H{o}},
  journal = {Journal of Rational Mechanics and Analysis},
  title   = {On the Eigen-values of Certain {Hermitian} Forms},
  year    = {1953},
  pages   = {767--800},
  volume  = {2},
}

@Article{Parter-61,
  author  = {S. V. Parter},
  journal = {Transactions of the American Mathematical Society},
  title   = {Extreme Eigenvalues of {Toeplitz} Forms and Applications to Elliptic Difference Equations},
  year    = {1961},
  pages   = {153--192},
  volume  = {99},
}

@Article{Bottcher-Grudsky-Maksimenko-Unterberger-09,
  author  = {A. B\"ottcher and S. M. Grudsky and E. A. Maksimenko and J. Unterberger},
  journal = {Integral Equations and Operator Theory},
  title   = {The First Order Asymptotics of the Extreme Eigenvectors of Certain {Hermitian} {Toeplitz} Matrices},
  year    = {2009},
  doi     = {10.1007/s00020-008-1646-x},
  number  = {2},
  pages   = {165--180},
  volume  = {63},
}

@Misc{Maximenko-10,
  author       = {E. A. Maximenko},
  title        = {On the Asymptotics of the Eigenvectors of Certain {Hermitian} {Toeplitz} Matrices},
  year         = {2010},
  howpublished = {Talk slides (joint work with A. B\"ottcher, S. M. Grudsky, and J. Unterberger), Ixtapa, Mexico},
  url          = {https://esfm.egormaximenko.com/presentations/Maximenko_presentation_2010_Ixtapa.pdf},
}

@Article{Bottcher-Bogoya-Grudsky-Maximenko-17,
  author  = {A. B\"ottcher and J. M. Bogoya and S. M. Grudsky and E. A. Maximenko},
  journal = {Sbornik: Mathematics},
  title   = {Asymptotics of Eigenvalues and Eigenvectors of {Toeplitz} Matrices},
  year    = {2017},
  number  = {11},
  pages   = {1578--1601},
  volume  = {208},
}

@Article{Riedel-Sidorenko-95,
  author  = {K. S. Riedel and A. Sidorenko},
  journal = {IEEE Transactions on Signal Processing},
  title   = {Minimum Bias Multiple Taper Spectral Estimation},
  year    = {1995},
  number  = {1},
  pages   = {188--195},
  volume  = {43},
}

@Article{Slepian-78,
  author  = {D. Slepian},
  journal = {The Bell System Technical Journal},
  title   = {Prolate Spheroidal Wave Functions, {Fourier} Analysis, and Uncertainty -- {V}: The Discrete Case},
  year    = {1978},
  number  = {5},
  pages   = {1371--1430},
  volume  = {57},
}

@Article{Thomson-82,
  author  = {D. J. Thomson},
  journal = {Proceedings of the IEEE},
  title   = {Spectrum estimation and harmonic analysis},
  year    = {1982},
  number  = {9},
  pages   = {1055--1096},
  volume  = {70},
}

@Article{Makhoul-81,
  author  = {J. Makhoul},
  journal = {IEEE Transactions on Acoustics, Speech, and Signal Processing},
  title   = {On the eigenvectors of symmetric {T}oeplitz matrices},
  year    = {1981},
  number  = {4},
  pages   = {868--872},
  volume  = {29},
}

@Article{Cantoni-Butler-76,
  author  = {A. Cantoni and P. Butler},
  journal = {Linear Algebra and its Applications},
  title   = {Eigenvalues and eigenvectors of symmetric centrosymmetric matrices},
  year    = {1976},
  number  = {3},
  pages   = {275--288},
  volume  = {13},
}

@Article{Serra-96,
  author  = {S. Serra},
  journal = {BIT Numerical Mathematics},
  title   = {On the extreme spectral properties of {T}oeplitz matrices generated by {$L^1$} functions with several minima/maxima},
  year    = {1996},
  number  = {1},
  pages   = {135--142},
  volume  = {36},
}

@Article{Davis-Kahan-70,
  author  = {C. Davis and W. M. Kahan},
  journal = {SIAM Journal on Numerical Analysis},
  title   = {The rotation of eigenvectors by a perturbation. {III}},
  year    = {1970},
  number  = {1},
  pages   = {1--46},
  volume  = {7},
}

@Article{Yu-Wang-Samworth-15,
  author  = {Y. Yu and T. Wang and R. J. Samworth},
  journal = {Biometrika},
  title   = {A useful variant of the {D}avis--{K}ahan theorem for statisticians},
  year    = {2015},
  number  = {2},
  pages   = {315--323},
  volume  = {102},
}

@Book{Van-Trees-02,
  author    = {H. L. {Van Trees}},
  publisher = {Wiley},
  title     = {Optimum Array Processing},
  year      = {2002},
}

@Article{Widom-58,
  author  = {H. Widom},
  journal = {Transactions of the American Mathematical Society},
  title   = {On the eigenvalues of certain {H}ermitian operators},
  year    = {1958},
  number  = {2},
  pages   = {491--522},
  volume  = {88},
}

@Article{Parter-61b,
  author  = {S. V. Parter},
  journal = {Transactions of the American Mathematical Society},
  title   = {On the Extreme Eigenvalues of {Toeplitz} Matrices},
  year    = {1961},
  number  = {2},
  pages   = {263--276},
  volume  = {100},
}

\end{document}